\RequirePackage{xr-hyper}
\documentclass[12pt]{iopjournal}

\usepackage{amsmath}
\usepackage{amssymb}
\usepackage{upgreek}
\usepackage{bm}
\usepackage{bbm}
\usepackage{booktabs}
\usepackage{graphicx}
\usepackage{multirow}
\usepackage[version=4]{mhchem}
\usepackage{siunitx}
\providecommand{\unit}{\si}
\usepackage[numbers,sort&compress]{natbib}
\usepackage[noabbrev]{cleveref}
\usepackage{etoolbox}
\pretocmd{\cite}{\unskip~}{}{}
\usepackage{needspace}
\usepackage{ragged2e}
\pretocmd{\subsection}{\Needspace{6\baselineskip}}{}{}
\usepackage{adjustbox}
\usepackage{pdflscape}
\usepackage{longtable}
\usepackage{array}
\usepackage{placeins}
\hypersetup{hidelinks}
\crefformat{equation}{Eq.~(#2#1#3)}
\crefformat{figure}{Fig.~#2#1#3}
\crefformat{table}{Table #2#1#3}
\newif\ifCombinedManuscript
\CombinedManuscriptfalse
\let\ManuscriptBaseHeadrule\headrule
\renewcommand{\headrule}{{\color{black}\ManuscriptBaseHeadrule}}
\let\ManuscriptBaseFootrule\footrule
\renewcommand{\footrule}{{\color{black}\ManuscriptBaseFootrule}}
\renewcommand{\articletype}[1]{%
  \noindent{\Large\sffamily Electronic Structure}\par
  \vspace{8mm}\noindent{\scriptsize\sffamily\bfseries\MakeUppercase{#1}}\par
  \vspace{3mm}}
\definecolor{StyleRevisionGreen}{HTML}{16703A}

\definecolor{RestructureBlue}{HTML}{0066CC}

\definecolor{AuditRevisionPurple}{HTML}{7030A0}

\let\Psi\varPsi
\let\Phi\varPhi

\newcommand{\jux}{\textendash}

\newcommand{\No}{N_{\mathrm{O}}}
\newcommand{\Nc}{N_{\mathrm{C}}}
\newcommand{\Nv}{N_{\mathrm{V}}}
\newcommand{\Nb}{N_{\mathrm{b}}}
\newcommand{\Ns}{N_{\mathrm{s}}}

\newcommand{\ket}[1]{|#1\rangle}
\newcommand{\kett}[1]{|#1\rangle\!\rangle}
\newcommand{\bra}[1]{\langle #1|}

\newcommand{\mel}[3]{\langle #1|#2 \ket{#3}}
\DeclareRobustCommand{\cm}{\unit{\per\centi\metre}}
\DeclareRobustCommand{\eV}{\unit{\electronvolt}}

\let\OriginalHline\hline
\newcommand{\hhline}{%
  \noalign{\vskip 2pt}%
  \OriginalHline
  \noalign{\vskip\doublerulesep}%
  \OriginalHline
  \noalign{\vskip 2pt}%
}
\renewcommand{\hline}{%
  \noalign{\vskip 2pt}%
  \OriginalHline
  \noalign{\vskip 2pt}%
}

\newcommand{\ii}{\mathbbm{i}}
\newcommand{\dd}{\mathop{}\!\mathrm{d}}
\newcommand{\trans}{\mathrm{T}}
\newcommand{\SnGreekUpright}{}
\ExplSyntaxOn 
\seq_new:N \l__sn_arrow_seq
\seq_new:N \l__sn_comma_seq
\int_new:N \l__sn_arrow_int
\int_new:N \l__sn_comma_int
\cs_new_protected:Npn \__sn_typeset_commas:n #1
  {
    \seq_set_split:Nnn \l__sn_comma_seq {,} {#1}
    \int_zero:N \l__sn_comma_int
    \seq_map_inline:Nn \l__sn_comma_seq
      {
        \int_incr:N \l__sn_comma_int
        \int_compare:nNnT {\l__sn_comma_int} > {1}
          {,\allowbreak}
        \mathrm{##1}
      }
  }
\cs_new_protected:Npn \SnTypeset #1
  {
    \group_begin:
      \SnGreekUpright
      \seq_set_split:Nnn \l__sn_arrow_seq {\to} {#1}
      \int_zero:N \l__sn_arrow_int
      \seq_map_inline:Nn \l__sn_arrow_seq
        {
          \int_incr:N \l__sn_arrow_int
          \int_compare:nNnT {\l__sn_arrow_int} > {1}
            {\to\allowbreak}
          \__sn_typeset_commas:n {##1}
        }
    \group_end:
  }
\ExplSyntaxOff
\DeclareRobustCommand{\Sn}[1]{\ensuremath{\SnTypeset{#1}}}

\newcommand{\ManuscriptTitle}{Spin--orbit state interaction within spin-adapted time-dependent density functional theory including spin-conserving and spin-flip excitations}

\newcommand{\BNUFirstAuthorName}{Bohan Zhang}
\newcommand{\BNUSecondAuthorName}{Hewang Zhao}
\newcommand{\BNUThirdAuthorName}{Longfei Chang}
\newcommand{\BNUCorrespondingAuthorName}{Zhendong Li}
\newcommand{\BNUCorrespondingAuthorEmail}{zhendongli@bnu.edu.cn}
\newcommand{\BNUEqualContributionStatement}{B. Zhang and H. Zhao contributed equally to this work.}

\newcommand{\BNUChemAffiliation}{Key Laboratory of Theoretical and Computational Photochemistry, Ministry of Education, College of Chemistry, Beijing Normal University, Beijing, 100875, China}
\newcommand{\BNUStudyAffiliation}{Institute for Advanced Study, Beijing Normal University, Beijing, 100875, China}

\newcommand{\BNUManuscriptAuthors}{%
  \author{\BNUFirstAuthorName$^{1,2,\dagger}$,
    \BNUSecondAuthorName$^{1,2,\dagger}$,
    \BNUThirdAuthorName$^{1,2}$,
    Wei-Hai Fang$^{1,2}$ and
    \BNUCorrespondingAuthorName$^{1,2,*}$}\par
  \affil{$^1$\BNUChemAffiliation}\par
  \affil{$^2$\BNUStudyAffiliation}\par
  \affil{$^\dagger$\BNUEqualContributionStatement}\par
  \affil{$^*$Author to whom any correspondence should be addressed.}\par
  \email{\BNUCorrespondingAuthorEmail}\par
}
\newcommand{\BNUSupplementaryTitleBlock}{%
  \articletype{Supplementary material}
  \title{Supplementary material for \\ \ManuscriptTitle}
  \BNUManuscriptAuthors
}
\newcommand{\BeginSupplementary}{%
  \clearpage
  \setcounter{page}{1}
  \renewcommand{\thepage}{S\arabic{page}}
  \setcounter{section}{0}
  \setcounter{equation}{0}
  \setcounter{table}{0}
  \setcounter{figure}{0}
  \renewcommand{\theequation}{S\arabic{equation}}
  \renewcommand{\thetable}{S\arabic{table}}
  \renewcommand{\thefigure}{S\arabic{figure}}
  \renewcommand{\theHsection}{supp.\arabic{section}}
  \renewcommand{\theHequation}{supp.\arabic{equation}}
  \renewcommand{\theHtable}{supp.\arabic{table}}
  \renewcommand{\theHfigure}{supp.\arabic{figure}}
}

\usepackage{docmute}
\CombinedManuscripttrue

\begin{document}

\articletype{Paper}
\title{\ManuscriptTitle}
\BNUManuscriptAuthors

\noindent

\begin{abstract}
We present a spin--orbit state-interaction approach within spin-adapted open-shell time-dependent density functional theory. Building on our earlier treatment of spin-conserving and spin-flip-up excitations, we extend the framework to include spin-flip-down states obtained from XSF-TDA. Within the Tamm--Dancoff approximation, these low-spin states are combined with X-TDA states from a common high-spin reference, enabling spin--orbit mixing across all three spin sectors. The approach is assessed through excitation energies and fine-structure splittings of heavy-element systems, molecular spin--orbit coupling constants, and an exploratory application to nitrogen-vacancy clusters. The benchmarks demonstrate its applicability to both spin--orbit-coupled spectra and interstate couplings, with improved coupling constants for selected diradicals and carbonyl compounds relative to conventional TDA. The combined X-TDA/XSF-TDA framework thus offers opportunities for studying molecular photophysics and spin defects in quantum information science.
\end{abstract}


\begingroup
\setlength{\JustifyingParindent}{8pt}
\justifying
\tolerance=1200
\clubpenalty=10000
\widowpenalty=10000
\displaywidowpenalty=10000
\section{Introduction}\label{sec:introduction}

Spin--orbit coupling (SOC) manifests itself in both the spectra and the photophysics of open-shell systems. In heavy atoms it splits atomic terms into fine-structure levels, while in molecules and coordination complexes it can mix low-lying electronic states and alter their energy ordering.\cite{2007-Weiss-Introduction,2015-Reiher-Relativistic} Even in molecules composed of light elements, SOC can open a decay pathway from an excited singlet to a nearby triplet.\cite{marian2012spin} Carbonyl compounds provide familiar examples in which the coupling depends strongly on the orbital character of the two states.\cite{gao2017evaluation,eomeeccsd2022} In the negatively charged nitrogen-vacancy (\ce{NV-}) centre in diamond, spin-selective intersystem crossing contributes to the optical initialisation and readout of the ground-state spin.\cite{gali2019ab,jin2025intersystem,wolfowicz2021guidelines} These phenomena pose two related questions for electronic-structure theory. How accurately can one describe the relative energies of the spin-free states, and how strongly does SOC couple a particular pair of states?

A state-interaction treatment addresses these questions by first calculating the spin-free states and then diagonalising the Hamiltonian with SOC in a basis of their spin components.\cite{malmqvist2002rassi,2000-Berning-Spinorbit} For molecules with several open shells, the choice of spin-free states is already a significant part of the problem. A high-spin state can often be represented by a single restricted open-shell determinant, whereas a lower-spin state with the same orbital occupations generally requires several determinants. The spin-flip approach exploits this difference by generating the lower-spin configurations through single spin-flipping excitations from the high-spin reference.\cite{krylov2001size,Shao2003SFTDDFT,krylov2008spin} For a diradical, for example, the open-shell singlet is then accessible from the same triplet reference used to describe spin-conserving excitations.

Linear-response time-dependent density functional theory (TD-DFT), particularly within the Tamm--Dancoff approximation (TDA), provides an economical means of obtaining the excited states for such a calculation.\cite{Runge1984TDDFT,Casida1995TDDFT,Hirata1999TDA} In conventional spin-flip TDA, the singly excited determinants need not span a spin-complete space, and the resulting spin contamination complicates the assignment of the multiplets that enter the SOC calculation.\cite{li2012theoretical} Spin-adapted open-shell TD-DFT addresses this problem by formulating the response equations for states of definite total spin.\cite{2010-Li-Spinadapted-I,2011-Li-Spinadapted-II,2011-Li-Spinadapted-III} Other developments for low-spin excited states include the spin-adapted equation-of-motion CI with DFT correction (SA-SF-DFT)\cite{zhang2015spin} and mixed-reference spin-flip (MRSF) TDA.\cite{lee2018eliminating,lee2019efficient}

In our earlier treatment of SOC within spin-adapted open-shell TD-DFT, the spin-free states comprised spin-conserving and spin-flip-up excitations, with $S_f=S_i$ and $S_f=S_i+1$, respectively, for a reference of spin $S_i$.\cite{2013-Li-Combining} Thus, for a triplet reference the singlets needed for singlet--triplet coupling lay outside the state-interaction space. Our subsequent spin-adapted spin-flip TDA (XSF-TDA) provides access to the $S_f=S_i-1$ states.\cite{2026-Zhao-Spinadapted} Here we use their configuration amplitudes to evaluate the SOC matrix elements and combine these states with the spin-conserving and spin-flip-up states of X-TDA. Chibueze and Visscher likewise included all three spin sectors in their restricted open-shell TDA treatment of SOC.\cite{chibueze2024soc,rokstdasoc} Their reported calculations used Q-SF-TDA for the spin-flip-down energies,\cite{rokstdasoc} whereas XSF-TDA retains a tensor-CIS spin-adaptation correction in the response equation.\cite{2026-Zhao-Spinadapted}

The remainder of this paper is organised as follows. \Cref{sec:theory} presents the theory, namely the X-TDA and XSF-TDA response equations with the ALDA0 and multicollinear approximations to the spin-flip exchange--correlation kernel,\cite{li2012theoretical,li2023noncollinear,zhang2025spin,wang2025zero} the state-interaction treatment of SOC, and the spin-separated relativistic Hamiltonian. \Cref{eq:implementation} summarises the software implementation and computational protocols. \Cref{sec:results} presents the benchmarks. We first assess SOC-mixed excitation energies and fine-structure splittings against spectroscopic data for atomic $p^3$, diatomic $\pi^2$, and octahedral $5d^3$ systems. These intervals depend on both the spin-free energy separations and the SOC matrix elements. To test the latter directly, we then compare singlet--triplet SOC constants in formaldehyde, acetone, biacetyl, and a set of small diradicals with coupled-cluster reference values.\cite{eomeeccsd2022,sfccsd2016,epifanovsky2015spin} Finally, we apply the same state-interaction treatment to the low-lying singlets and triplets of the \ce{NV-} centre in a series of diamond clusters. \Cref{sec:conclusion} summarises the main findings and discusses future developments.

\Needspace{9\baselineskip}
\section{Theory}\label{sec:theory}
\subsection{Conventional TDA and the XC kernel}\label{sec:tda}
We use the following convention for labelling the molecular orbitals: $\{i,j,k,l,\cdots\}$ for doubly occupied orbitals, $\{a,b,c,d,\cdots\}$ for virtual orbitals, $\{t,u,v,w,x,y\}$ for open-shell orbitals, and $\{p,q,r,s,\cdots\}$ for unspecified orbitals. Greek indices $\sigma,\tau,\alpha,\beta$ are used to denote electron spin. Adiabatic TDA then amounts to solving the following eigenvalue problem:
\begin{equation}
    \mathbf{A}\mathbf{X}_\lambda = \omega_\lambda\mathbf{X}_\lambda.
    \label{eq:tda}
\end{equation}
The orbital Hessian matrix $\mathbf{A}^{\sigma\tau,\sigma'\tau'}=[A_{pq,rs}^{\sigma\tau,\sigma'\tau'}]$ is defined elementwise for canonical or localised molecular orbitals as
\begin{equation}
    A_{pq,rs}^{\sigma\tau,\sigma'\tau'}
    = \delta_{\sigma\sigma'}\delta_{\tau\tau'}
    (\delta_{qs}f_{pr}^{\sigma}-\delta_{pr}f_{sq}^{\tau})
    + K_{pq,rs}^{\sigma\tau,\sigma'\tau'}.\label{eq:tda-hessian}
\end{equation}
No spin adaptation is imposed in this formulation; we refer to it as unrestricted TDA, and to its spin-flip form as unrestricted spin-flip TDA (USF-TDA).

The elements $f_{pq}^{\sigma}$ of the Kohn\jux Sham matrix are defined as
\begin{equation}
    f_{pq}^{\sigma}
    = h_{pq}^{\sigma}
    + \sum_{\sigma'}\sum_{k\in\mathrm{occ}_{\sigma'}} (p_{\sigma}q_{\sigma}|k_{\sigma'}k_{\sigma'})
    + (p_{\sigma}|v_{\mathrm{xc}}^{\sigma}|q_{\sigma})
    - \sum_{\sigma'}\sum_{k\in\mathrm{occ}_{\sigma'}} c_{\mathrm{X}}(p_{\sigma}k_{\sigma'}|k_{\sigma'}q_{\sigma}),
    \label{eq:ks-fock}
\end{equation}
using Mulliken notation for the integrals. The matrix $h_{pq}^{\sigma}$ contains the kinetic energy and nuclear attraction, and $v_{\mathrm{xc}}^{\sigma}$ is the XC potential for spin $\sigma$. The last term accounts for exact exchange, with $c_{\mathrm{X}}$ denoting its fraction in a hybrid functional. Here, $\mathrm{occ}_{\sigma'}$ is the set of occupied orbitals of spin $\sigma'$, including the singly occupied orbitals only in the occupied spin channel.

The elements $K_{pq,rs}^{\sigma\tau,\sigma'\tau'}$ of the coupling matrix are defined as
\begin{equation}
    K^{\sigma\tau,\sigma'\tau'}_{pq,rs}
    = (p_{\sigma}q_{\tau}|s_{\tau'}r_{\sigma'})
    - c_{\mathrm{X}}(p_{\sigma}r_{\sigma'}|s_{\tau'}q_{\tau})
    + K_{\mathrm{XC},pq,rs}^{\sigma\tau,\sigma'\tau'}.
    \label{eq:tda-xc}
\end{equation}
The first two terms are the two-electron Coulomb and exact-exchange contributions, and the last term is the density-functional XC contribution. Under the adiabatic approximation, the XC-kernel matrix elements involve the real-valued Kohn\jux Sham orbitals $\psi_{p\sigma}(\mathbf{r})$ and, for spin-conserving excitations ($\Delta M_S=0$), read
\begin{equation}
    K_{\mathrm{XC},pq,rs}^{\sigma\sigma,\tau\tau}
    = \iint_{\mathbb{R}^3\times\mathbb{R}^3} \psi_{p\sigma}(\mathbf{r})\psi_{q\sigma}(\mathbf{r})
    \frac{\delta v_{\mathrm{xc}}^{\sigma}(\mathbf{r})}
    {\delta\rho_{\tau}(\mathbf{r}')}
    \bigg|_{(\rho_{0},\nabla\rho_{0})}
    \psi_{s\tau}(\mathbf{r}')\psi_{r\tau}(\mathbf{r}')
    \dd\mathbf{r}\dd\mathbf{r}'.
    \label{eq:spin-conserving-xc}
\end{equation}

For spin-flip excitations ($\Delta M_S=\pm1$), we consider two approximations to the spin-flip kernel in this work. The Wang--Ziegler kernel reads\cite{wang2004time}
\begin{equation}
    \begin{aligned}
        \relax K_{\mathrm{XC},pq,rs}^{\sigma\bar{\sigma},\sigma\bar{\sigma}}
        &= \int_{\mathbb{R}^3} \psi_{p\sigma}(\mathbf{r})\psi_{q\bar{\sigma}}(\mathbf{r})
        f_{\mathrm{xc}}^{\sigma\bar{\sigma}}(\mathbf{r})
        \psi_{s\bar{\sigma}}(\mathbf{r})\psi_{r\sigma}(\mathbf{r})\dd\mathbf{r},\\
        f_{\mathrm{xc}}^{\sigma\bar{\sigma}}(\mathbf{r})
        &= \frac{v_{\mathrm{xc}}^{\sigma}(\mathbf{r})-v_{\mathrm{xc}}^{\bar{\sigma}}(\mathbf{r})}
        {\rho_{\sigma}(\mathbf{r})-\rho_{\bar{\sigma}}(\mathbf{r})}
        \bigg|_{(\rho_{0},\nabla\rho_{0})}
        \qquad(\rho_\sigma\neq\rho_{\bar\sigma}).
    \end{aligned}
    \label{eq:spin-flip-xc}
\end{equation}
The barred indices denote the spin-flipped orbital space.
Whereas this expression is well behaved for LDA, the factors $(\rho_{\sigma}-\rho_{\bar{\sigma}})^{-1}$ in \cref{eq:spin-flip-xc} can cause numerical instability for GGA functionals when $\rho_{\sigma}\approx\rho_{\bar{\sigma}}$ at a grid point, as the numerator does not necessarily vanish. The ALDA0 (adiabatic LDA with the gradient terms set to zero) kernel avoids this source of instability by neglecting the density-gradient contributions of GGA functionals and retaining only the LDA part of the kernel.\cite{li2012theoretical}

An alternative construction that retains the semilocal gradient information is provided by the multicollinear (MCOL) approach.\cite{li2023noncollinear,zhang2025spin,wang2025zero} The corresponding XC-kernel matrix elements are
\begin{equation}
    \relax [K_{\mathrm{XC}}^{\perp,\mathrm{MCOL}}]_{\bar{p}q,\bar{r}s}
    = 2\iint \psi_{\bar{p}}(\mathbf{r})\psi_{q}(\mathbf{r})
    \left.
    \frac{\delta^{2}E_{\mathrm{xc}}^{\mathrm{MCOL}}}
    {\delta m_{x}(\mathbf{r})\delta m_{x}(\mathbf{r}')}
    \right|_{\mathbf{m}=(0,0,m_z)}
    \psi_{s}(\mathbf{r}')\psi_{\bar{r}}(\mathbf{r}')
    \dd\mathbf{r}\dd\mathbf{r}',
    \label{eq:multicollinear}
\end{equation}

For semilocal functionals, the same transverse kernel can equivalently be constructed from the longitudinal collinear kernel through the magnetization-path average\cite{wang2025zero}
\begin{equation}
    \mathbf{K}_{\mathrm{xc}}^{\perp,\mathrm{MCOL}}[D_z]
    = 2\int_{0}^{1}\mathbf{K}_{\mathrm{xc}}^{zz}[tD_z]\dd t,
    \label{eq:mc-path-average}
\end{equation}
which makes explicit why the multicollinear kernel remains nonzero for pure functionals. Here, $m_x,m_y,m_z$ are the Cartesian components of the magnetization, with $m_z=D_z$, and $D_z(\mathbf{r})=\rho_{\alpha}(\mathbf{r})-\rho_{\beta}(\mathbf{r})$ denotes the collinear real-space spin-magnetization density.

\subsection{X-TDA and XSF-TDA}\label{sec:xtda-xsftda}

Conventional TDA can produce spin-contaminated states in both the spin-conserving and spin-flip-down channels of a high-spin open-shell reference.\cite{casida2005,IPATOV200960} This problem arises because classifying configurations only by their spin-orbital excitation rank does not ensure spin adaptation in open-shell systems. Spin-adapted TD-DFT addresses this problem using the tensor equation-of-motion formalism.\cite{2010-Li-Spinadapted-I,2011-Li-Spinadapted-II} The tensor construction uses all components of the reference multiplet $S_i$, unlike approaches based on a single component.\cite{vahtras2007}

The core idea of X-TDA is to keep the conventional TDA matrix and to add only the correction needed for spin adaptation. In X-TDA, the correction is derived from the spin-adapted random phase approximation (S-RPA), such that the response matrix can be written as\cite{2011-Li-Spinadapted-III}
\begin{align}
    \mathbf{A} &= \mathbf{A}(S_i=\infty) + \Delta\mathbf{A}^{\mathrm{RPA}},
    \label{eq:xtda}\\
    \Delta\mathbf{A}^{\mathrm{RPA}} &= \mathbf{A}^{\mathrm{RPA}}(S_i)-\mathbf{A}^{\mathrm{RPA}}(S_i=\infty).
\end{align}
The first term, the $S_i\to\infty$ limit of the response matrix, is identical to the conventional TDA matrix expressed in the spin-tensor basis. The second term supplies the spin adaptation as the difference between the S-RPA matrices at the actual reference spin $S_i$ and in this limit.

The X-TDA construction applies directly to the spin-conserving and spin-flip-up channels. For spin-flip-down excitations from a high-spin restricted open-shell Kohn\jux Sham (ROKS) reference with $S_i\geq1$ and $\No=2S_i$, XSF-TDA applies the same correction strategy as X-TDA, together with a projection onto the nonredundant excitation subspace\cite{2026-Zhao-Spinadapted}:
\begin{equation}
    \tilde{\mathbf{A}}^{\mathrm{XSF\textrm{-}TDA}}
    = \mathbf{V}^{\trans}
    \big[\mathbf{A}^{\mathrm{USF\textrm{-}TDA}}
    + g_{\mathrm{X}}\Delta\mathbf{A}^{\mathrm{TCIS}}(S_i)\big]
    \mathbf{V},
    \label{eq:XSFTDA}
\end{equation}
\begin{samepage}
\noindent where $\mathbf{V}=\operatorname{diag}(\mathbf{I}_{\mathrm{rest}},\mathbf{V}^{\mathrm{O_1O_1}})$ acts in the full excitation space. The submatrix $\mathbf{V}^{\mathrm{O_1O_1}}=[V_{vu}^{\mathrm{O_1O_1}}]$ has dimensions $\No\times(\No-1)$, with $\No$ the number of open-shell spatial orbitals. One possible choice is\cite{1979Spin}
\begin{equation}
    \mathbf{V}^{\mathrm{O_1O_1}}=\begin{bmatrix}
        \frac{\No-1}{\sqrt{\No(\No-1)}}& 0 & \dots & 0\\
        -\frac{1}{\sqrt{\No(\No-1)}}& \frac{\No-2}{\sqrt{(\No-1)(\No-2)}} & \dots&0\\
        \vdots&\vdots&\ddots&\vdots\\
        -\frac{1}{\sqrt{\No(\No-1)}}& -\frac{1}{\sqrt{(\No-1)(\No-2)}}&\dots&\frac{1}{\sqrt{2}}\\
        -\frac{1}{\sqrt{\No(\No-1)}}&-\frac{1}{\sqrt{(\No-1)(\No-2)}}&\dots&-\frac{1}{\sqrt{2}}
    \end{bmatrix}.
    \label{eq:Vo1o1}
\end{equation}
\end{samepage}
This transformation removes the redundant equal superposition of the $\No$ open--open configurations and retains the nonredundant $S_f=S_i-1$ subspace.

The elements of $\mathbf{A}^{\mathrm{USF\textrm{-}TDA}}$ in \cref{eq:XSFTDA} are those of the unrestricted Hessian in \cref{eq:tda-hessian}. The correction $\Delta\mathbf{A}^{\mathrm{TCIS}}(S_i)$ is derived from tensor configuration interaction singles (TCIS), whose matrix elements are provided in previous work\cite{2026-Zhao-Spinadapted}. It incorporates effects of the spin-adapted core--open (CO), open--virtual (OV), and core--virtual (CV) configurations absent from USF-TDA, and changes both the response vectors and the excitation energies.\cite{2026-Zhao-Spinadapted,zhao2026xsfmcol}
Because the DFT response matrix already contains correlation effects, the full TCIS correction may double count correlation. We therefore introduce empirical, kernel-dependent attenuation factors:
\begin{equation}
\begin{gathered}
 g_{\mathrm{X}}^{\mathrm{ALDA0}}
 = (1-g_{\mathrm{LDA}})c_{\mathrm{X}}+g_{\mathrm{LDA}},
 \quad g_{\mathrm{LDA}}=0.3,\\
 g_{\mathrm{X}}^{\mathrm{MCOL}}
 = s_{\mathrm{X}}g_{\mathrm{X}}^{\mathrm{ALDA0}},
 \quad s_{\mathrm{X}}=4(c_{\mathrm{X}}-\tfrac12)^2,
\end{gathered}
 \label{eq:gx}
\end{equation}
The ALDA0 interpolation was introduced in our previous work,\cite{2026-Zhao-Spinadapted} while the additional MCOL factor further attenuates the correction when semilocal gradient contributions are retained; its dependence on $c_{\mathrm{X}}$ was calibrated using benchmark singlet--triplet gaps.\cite{zhao2026xsfmcol} These definitions apply to the GGA and global hybrid functionals used here.

XSF-TDA and Q-SF-TDA by Chibueze and Visscher differ in their treatment of the spin-adaptation correction.\cite{chibueze2025spin} In the notation of \cref{eq:XSFTDA}, Q-SF-TDA amounts to neglecting the correction $\Delta\mathbf{A}^{\mathrm{TCIS}}(S_i)$, whereas XSF-TDA retains it with the kernel-dependent attenuation factor $g_{\mathrm{X}}$.\cite{chibueze2025spin,2026-Zhao-Spinadapted}

\subsection{State-interaction treatment of SOC}\label{sec:SOCSI}
The X-TDA and XSF-TDA states provide the spin-free basis for the SOC calculation. Here, we use a perturbative two-step treatment of SOC through state interaction among selected spin-free multiplets.\cite{2000-Berning-Spinorbit,2013-Li-Combining,2022-Zhai-Comparison} Following the effective-Hamiltonian construction of quasi-degenerate perturbation theory,\cite{2009-Shavitt-Manybody} the state-interaction Hamiltonian $\mathbf{H}^{\mathrm{eff}}=[H^{\mathrm{eff}}_{IJ}]$ in the selected model space is
\begin{equation}
	\mathbf{H}^{\mathrm{eff}}
	=
	\bm{\Omega} + \mathbf{H}^{\mathrm{SO}}.\label{eq:socsi-effective-hamiltonian}
\end{equation}
Here, $\bm{\Omega}=[\Omega_{IJ}]$ contains the spin-free excitation energies, $\Omega_{IJ}=\omega_I\delta_{IJ}$, and $\mathbf{H}^{\mathrm{SO}}=[H^{\mathrm{SO}}_{IJ}]$ contains the SOC matrix elements. Every selected multiplet contributes all $2S+1$ spin components, and the reference multiplet, when included, has spin-free energy zero. Diagonalisation of $\mathbf{H}^{\mathrm{eff}}$ yields the SOC-mixed state coefficients and eigenvalues $\varepsilon_n$ measured from the common spin-free reference; excitation energies relative to the SOC ground level are $\varepsilon_n-\varepsilon_0$.

To evaluate the SOC matrix, each spin-free state is expanded in spin-adapted configurations, $\ket{\Psi_I}=\sum_K X_{KI}\ket{\Phi_K}$. For the spin-separated relativistic Hamiltonian used here, the effective one-electron operator is
\begin{equation}
	\hat{h}^{\mathrm{SO}}
	=
	\ii
	\sum_{i=1}^N \sum_{j=x,y,z}
	\hat{\sigma}_j(i) \hat{V}^j(i),\label{eq:soc-one-electron-integral}
\end{equation}
where $\hat{\sigma}_j(i)$ is the $j$-th Pauli operator acting on electron $i$, $\hat V^j(i)$ is the corresponding real spatial operator, and $N$ is the number of electrons. In the MO basis, $\mathbf{h}^{\mathrm{SO}}$ has the $2\times2$ spin block $h_{pq}^{\mathrm{SO}}=\ii\sum_j\bm{\sigma}_jV_{pq}^j$, where $V_{pq}^j=\langle p|\hat V^j|q\rangle$. For real spatial orbitals, $V_{pq}^j=-V_{qp}^j$; the construction of these integrals is given in \cref{sec:sfX2C+so-DKH1}. For the spin-adapted matrix-element evaluation, the operator is expressed in terms of rank-one spin tensors:
\begin{equation}
	\hat{h}^{\mathrm{SO}}
	=
	\sum_{pq}
	\sum_{m=-1,0,1}
	h_{pq}^{-m}\hat{T}_{pq}^\dagger(1,m),\label{eq:soc-spin-tensor-expansion}
\end{equation}
where the components of the spin tensor operator are
\begin{align}
	\hat{T}_{pq}^\dagger(1,1) &= -\hat{p}_\alpha^\dagger \hat{q}_\beta,\label{eq:spin-tensor-components}\\
	\hat{T}_{pq}^\dagger(1,0) &= \frac{1}{\sqrt{2}}\big(\hat{p}_\alpha^\dagger \hat{q}_\alpha - \hat{p}_\beta^\dagger\hat{q}_\beta\big),\\
	\hat{T}_{pq}^\dagger(1,-1) &= \hat{p}_\beta^\dagger \hat{q}_\alpha,
\end{align}
and the corresponding integrals read
\begin{align}
	h_{pq}^{1} &= \ii V_{pq}^x - V_{pq}^y,\label{eq:hpq1}\\
	h_{pq}^{0} &= \ii\sqrt{2}V_{pq}^z,\label{eq:hpq0}\\
	h_{pq}^{-1} &= -\ii V_{pq}^x - V_{pq}^y.\label{eq:hpq-1}
\end{align}
The state-to-state coupling reduces to a sum over configuration-to-configuration matrix elements:
\begin{equation}
	H^{\mathrm{SO}}_{IJ}=\mel{\Psi_I}{\hat{h}^{\mathrm{SO}}}{\Psi_J}
	=\sum_{KL}X^{*}_{KI}X_{LJ}\mel{\Phi_K}{\hat{h}^{\mathrm{SO}}}{\Phi_L}.\label{eq:socsi-matrix-elements}
\end{equation}
For $\bra{\Phi_K}=\bra{\Phi_K^{S M_S}}$ and $\ket{\Phi_L}=\ket{\Phi_L^{S'M_S'}}$, the Wigner\jux Eckart theorem separates the spin-projection dependence from the spatial part of the matrix element:
\begin{align}
	\mel{\Phi_K^{S M_S}}{\hat{h}^{\mathrm{SO}}}{\Phi_L^{S'M_S'}}
	&=
	\sum_{pq}\sum_m h_{pq}^{-m} \times
	\mel{\Phi_K^{S M_S}}{\hat{T}_{pq}^\dagger(1,m)}{\Phi_L^{S'M_S'}}\\
	\mel{\Phi_K^{S M_S}}{\hat{T}_{pq}^\dagger(1,m)}{\Phi_L^{S'M_S'}}
	&=
	(-1)^{S-M_S}\begin{pmatrix}
		S & 1 & S'\\
		-M_S & m & M_S'
	\end{pmatrix}
	\times
	\langle \Phi_K^{S} \| \hat{T}_{pq}^\dagger(1) \| \Phi_L^{S'} \rangle\\
	\mel{\Phi_K^{SS}}{\hat{T}_{pq}^\dagger(1,S-S')}{\Phi_L^{S'S'}}
	&=
	\begin{pmatrix}
		S & 1 & S'\\
		-S & S-S' & S'
	\end{pmatrix}
	\times
	\langle \Phi_K^{S} \| \hat{T}_{pq}^\dagger(1) \| \Phi_L^{S'} \rangle,
\end{align}
where the quantities in parentheses are Wigner $3j$ symbols and $\langle \Phi_K^{S} \| \hat{T}_{pq}^\dagger(1) \| \Phi_L^{S'} \rangle$ is the reduced matrix element. A general spin-component coupling can thus be recovered from the corresponding highest-spin-component coupling:
\begin{align}
	\mel{\Phi_K^{S M_S}}{\hat{h}^{\mathrm{SO}}}{\Phi_L^{S'M_S'}}
	&=
	w(S,M_S,S',M_S')\mel{\Phi_K^{SS}}{\hat{h}^{M_S'-M_S}}{\Phi_L^{S'S'}},\label{eq:hso-mel}\\
	\mel{\Phi_K^{SS}}{\hat{h}^{m}}{\Phi_L^{S'S'}}
	&=
	\sum_{pq}h_{pq}^{m}
	\mel{\Phi_K^{SS}}{\hat{T}_{pq}^\dagger(1,S-S')}{\Phi_L^{S'S'}},\label{eq:hm-mel}
\end{align}
where the geometry factor is
\begingroup
\setlength{\arraycolsep}{2pt}
\begin{equation}
	w(S,M_S,S',M_S') = (-1)^{S-M_S}\begin{pmatrix}
		S & 1 & S'\\
		-M_S & M_S-M_S' & M_S'
	\end{pmatrix} / \begin{pmatrix}
		S & 1 & S'\\
		-S & S-S' & S'
	\end{pmatrix}.\label{eq:gfw}
\end{equation}
\endgroup
The singlet--singlet coupling vanishes, $\mel{\Phi_K^{00}}{\hat{h}^{\mathrm{SO}}}{\Phi_L^{00}}=0$, so \cref{eq:gfw} is not required for $S=S'=0$. The $3j$ symbols enforce $|S-S'|\leq 1$ and $|M_S-M_S'|\leq 1$, leaving only $S'=S$ and $S'=S\pm 1$. For the highest-spin components, the SOC integral index in \cref{eq:hm-mel} is $M_S'-M_S=S'-S$.

The remaining highest-spin-component couplings in \cref{eq:hso-mel} are evaluated in a spin-adapted configuration basis. An excited configuration in X-TDA or XSF-TDA is generated by coupling a one-body tensor excitation to the tensor reference:
\begin{equation}
	\ket{\Phi^{S'S'}} = [\hat{q}^\dagger_{S'}\times\kett{\Phi_0^S}]^{S'}_{S'}.
\end{equation}
In the following classification, $S$ denotes the reference spin $S_i$, rather than the arbitrary bra spin used in \cref{eq:gfw}. Following previous work,\cite{2010-Li-Spinadapted-I} the excitation operators are grouped by their change in total spin:
\begin{align}
    \hat{q}^\dagger_{S'=S+1} &= \{
    \hat{T}^\dagger_{\mathrm{CV}}(1)
    \},\\
    \hat{q}^\dagger_{S'=S} &= \{
    \hat{S}^\dagger_{\mathrm{CV}}(0),
    \hat{S}^\dagger_{\mathrm{CO}}(0),
    \hat{S}^\dagger_{\mathrm{OV}}(0),
    \hat{T}^\dagger_{\mathrm{CV}}(1)
    \},\\
    \hat{q}^\dagger_{S'=S-1} &= \{
    \hat{T}^\dagger_{\mathrm{CV}}(1),
    \hat{T}^\dagger_{\mathrm{CO}}(1),
    \hat{T}^\dagger_{\mathrm{OV}}(1),
	\hat{T}^\dagger_{\mathrm{OO}}(1)
	\}.
\end{align}
Here, $\hat S^\dagger(0)$ and $\hat T^\dagger(1)$ denote singlet and triplet one-body spin-tensor operators, respectively, while CV, CO, OV, and OO label core--virtual, core--open, open--virtual, and open--open transitions. The explicit spin-adapted configurations and their orthonormalisation were given in our previous work\cite{2010-Li-Spinadapted-I,2013-Li-Combining,2026-Zhao-Spinadapted} and are summarised in section~2 of the Supplementary Material; here they serve directly as the basis for the SOC matrix elements.
The open--open configurations are further divided into $\mathrm{O_1O_2}$ and $\mathrm{O_1O_1}$ classes. Together with the reference state $\ket{\Phi_0^{SS}}$, the resulting ten excited configuration classes give 11 configuration classes. In the real spin-adapted configuration basis used here, exchanging the two configurations at fixed $m$ gives
\begin{equation}
    \mel{\Phi_K^{SS}}{\hat{h}^{m}}{\Phi_L^{S'S'}}
    = -(-1)^{S-S'}
    \mel{\Phi_L^{S'S'}}{\hat{h}^{m}}{\Phi_K^{SS}}.
  \label{eq:fixed-m-exchange}
\end{equation}
The resulting matrix elements are summarised in section~3 of the Supplementary Material.

\subsection{Spin-separated relativistic Hamiltonian}\label{sec:sfX2C+so-DKH1}
The state-interaction construction requires a relativistic Hamiltonian partitioned into spin-free and spin-dependent parts,
\begin{equation}
	\hat{H} = \hat{H}^{\mathrm{sf}} + \hat{H}^{\mathrm{sd}}.\label{eq:relativistic-hamiltonian-partition}
\end{equation}
The spin-free part $\hat{H}^{\mathrm{sf}}$ determines the SCF reference and response states, whereas $\hat{H}^{\mathrm{sd}}$ enters only when the SOC matrix is assembled. In this work, we use the following forms of spin-free and spin-dependent terms\cite{2013-Li-Combining}:
\begin{align}
	\hat{H}^{\mathrm{sf}} &=
	\sum_{pq\sigma}(h_{+,\mathrm{sf}})_{pq}\hat{p}_\sigma^\dagger\hat{q}_\sigma
	+
	\frac{1}{2}\sum_{pqrs\sigma\tau}(pr|qs)\hat{p}_\sigma^\dagger\hat{q}_\tau^\dagger\hat{s}_\tau\hat{r}_\sigma,\label{eq:spin-free-hamiltonian}\\
	\hat{H}^{\mathrm{sd}} &=
	\sum_{pq\sigma\tau}\Big[
		(E_{+,1})_{pq} + (F_{\mathrm{SO,2e}})_{pq}
	\Big]_{\sigma\tau}\hat{p}_\sigma^\dagger \hat{q}_\tau.\label{eq:spin-dependent-hamiltonian}
\end{align}
The effective one-electron matrices are denoted by \mbox{$\mathbf{h}_{+,\mathrm{sf}}=[(h_{+,\mathrm{sf}})_{pq}]$}, \mbox{$\mathbf{E}_{+,1}=[(E_{+,1})_{pq}]$}, and \mbox{$\mathbf{F}_{\mathrm{SO,2e}}=[(F_{\mathrm{SO,2e}})_{pq}]$}; the latter two have $2\times2$ blocks in spin space. The orbital-index and integral conventions follow \cref{sec:tda}, and the spatial orbitals are real. The indices $\mu,\nu,\lambda,\kappa$ label functions in the decontracted AO basis used for the X2C construction.

When $(h_{+,\mathrm{sf}})_{pq}=h_{pq}$, i.e., when the nonrelativistic one-electron integrals are used directly, scalar-relativistic effects are neglected in the SCF calculation.
When scalar-relativistic effects are included, we employ the exact two-component (X2C) relativistic Hamiltonian\cite{2006-Kutzelnigg-Quasirelativistic, 2007-Liu-Quasirelativistic, 2010-Liu-Ideas, 2012-Li-Spin, 2014-Li-Spin}, for which $(h_{+,\mathrm{sf}})_{pq}=(h_{+,\mathrm{sf}}^{\mathrm{X2C}})_{pq}$. In the decontracted AO basis, the X2C one-electron matrix $\mathbf{h}_{+,\mathrm{sf}}^{\mathrm{X2C}}=[(h_{+,\mathrm{sf}}^{\mathrm{X2C}})_{\mu\nu}]$ is given by
\begin{align}
	\mathbf{h}_{+,\mathrm{sf}}^{\mathrm{X2C}}
	&= \mathbf{R}_{+,0}^\dagger\Big[
	\mathbf{V}_{\mathrm{nuc}} + \mathbf{T}\mathbf{X}_0 + \mathbf{X}_0^\dagger \mathbf{T}
	+ \mathbf{X}_0^\dagger\Big(\frac{1}{4c^2}\mathbf{W}^{\mathrm{sf}}-\mathbf{T}\Big)\mathbf{X}_0
	\Big]\mathbf{R}_{+,0},\label{eq:x2c-hamiltonian}\\
	\mathbf{R}_{+,0} &= \mathbf{S}^{-1/2}\big(
	\mathbf{S}^{-1/2}\tilde{\mathbf{S}}_{+,0}\mathbf{S}^{-1/2}
	\big)^{-1/2}\mathbf{S}^{1/2},\label{eq:x2c-renormalization}\\
	\tilde{\mathbf{S}}_{+,0} &= \mathbf{S}+\frac{1}{2c^2}\mathbf{X}^\dagger_0\mathbf{T}\mathbf{X}_0.\label{eq:x2c-modified-overlap}
\end{align}
Here, $c$ is the speed of light, $\mathbf{S}=[S_{\mu\nu}]$, $\mathbf{T}=[T_{\mu\nu}]$, and $\mathbf{V}_{\mathrm{nuc}}=[V_{\mu\nu}]$ are the overlap, kinetic-energy, and nuclear-attraction matrices, respectively, and $\hat{V}$ is the nuclear-attraction operator with matrix representation $\mathbf{V}_{\mathrm{nuc}}$. The matrix $\mathbf{W}^{\mathrm{sf}}=[W^{\mathrm{sf}}_{\mu\nu}]$ has the elements
\begin{equation}
	W^{\mathrm{sf}}_{\mu\nu}
	= \mel{\mu}{\sum_{i=x,y,z}\hat{p}_i\hat{V}\hat{p}_i}{\nu},\label{eq:W-sf}
\end{equation}
where $\hat{p}_i$ is the $i$-th Cartesian component of the momentum operator.
The decoupling matrix $\mathbf X_0$ is obtained from the positive-energy solutions of the spin-free Dirac equation in a restricted kinetically balanced basis\cite{2006-Kutzelnigg-Quasirelativistic,2007-Liu-Quasirelativistic}.

In spin-dependent products below, a spatial matrix such as $\mathbf X_0$ or $\mathbf R_{+,0}$ is understood as $\mathbf I_2\otimes\mathbf X_0$ or $\mathbf I_2\otimes\mathbf R_{+,0}$, respectively; the identity factors are suppressed. For the spin-dependent term, we use the first-order spin\jux orbit Douglas\jux Kroll\jux Hess (so-DKH1) Hamiltonian on top of sf-X2C\cite{2012-Li-Spin,2014-Li-Spin}:
\begin{align}
	\mathbf{E}_{+,1} &= \frac{1}{4c^2}\mathbf{R}^\dagger_{+,0}\mathbf{X}_0^\dagger \mathbf{W}^{\mathrm{sd}} \mathbf{X}_0 \mathbf{R}_{+,0},\label{eq:so-dkh1-one-electron}\\
	\mathbf{W}^{\mathrm{sd}}&=[W^{\mathrm{sd}}_{\mu\nu}],\quad
	W^{\mathrm{sd}}_{\mu\nu} = \ii \mel{\mu}{\sum_{ijk}\bm{\sigma}_i\varepsilon_{ijk}
	\hat{p}_j\hat{V}\hat{p}_k}{\nu}.\label{eq:W-sd}
\end{align}
Here, $\varepsilon_{ijk}$ is the Levi\jux Civita symbol and $i,j,k\in\{x,y,z\}$.

The two-electron term is treated within the spin\jux orbit mean-field (SOMF) approximation\cite{hess1996somf,2013-Li-Combining,2014-Li-Spin}:
\begin{align}
	\mathbf{F}_{\mathrm{SO,2e}} &= \mathbf{R}_{+,0}^\dagger \mathbf{L}_{\mathrm{SO,2e}}\mathbf{R}_{+,0},\label{eq:so-dkh1-two-electron}\\
	\mathbf{L}_{\mathrm{SO,2e}} &= \frac{1}{4c^2}\big[
	\mathbf{G}_{\mathrm{SO}}^{\mathrm{LL}} +\mathbf{G}_{\mathrm{SO}}^{\mathrm{LS}}\mathbf{X}_0
	+\mathbf{X}_0^\dagger \mathbf{G}_{\mathrm{SO}}^{\mathrm{SL}}
	+\mathbf{X}_0^\dagger \mathbf{G}_{\mathrm{SO}}^{\mathrm{SS}}\mathbf{X}_0
	\big].\label{eq:so-dkh1-intermediate}
\end{align}
The matrices $\mathbf{G}_{\mathrm{SO}}^{XY}=[G_{\mathrm{SO},\mu\nu}^{XY}]$, with
$X,Y\in\{\mathrm{L},\mathrm{S}\}$, are expanded in the Pauli matrices as
\begin{equation}
	\mathbf{G}_{\mathrm{SO}}^{XY}=\ii\sum_{i=x,y,z}\bm{\sigma}_i \mathbf{g}^{XY,i},\label{eq:G-SO-pauli}
\end{equation}
where the spatial matrices $\mathbf{g}^{XY,i}=[g_{\mu\nu}^{XY,i}]$ are given elementwise by\cite{2013-Li-Combining,2014-Li-Spin}
\begin{align}
	g_{\mu\nu}^{\mathrm{LL},i} &= -2\sum_{\lambda\kappa}
	K_{\lambda\mu,\kappa\nu}^{i}P_{\lambda\kappa}^{\mathrm{SS}},\label{eq:spatial-so-matrices}\\
	g_{\mu\nu}^{\mathrm{LS},i} &= -\sum_{\lambda\kappa}
	\big(K_{\mu\lambda,\kappa\nu}^{i}
	+K_{\lambda\mu,\kappa\nu}^{i}\big)P_{\lambda\kappa}^{\mathrm{LS}}=-g_{\nu\mu}^{\mathrm{SL},i},\label{eq:spatial-so-matrices-ls}\\
	g_{\mu\nu}^{\mathrm{SS},i} &= -2\sum_{\lambda\kappa}
	\big(K_{\mu\nu,\kappa\lambda}^{i}
	+K_{\mu\nu,\lambda\kappa}^{i}
	-K_{\mu\lambda,\nu\kappa}^{i}\big)P_{\lambda\kappa}^{\mathrm{LL}}.
	\label{eq:spatial-so-matrices-ss}
\end{align}
The spin-averaged density matrices $\mathbf{P}^{XY}=[P_{\mu\nu}^{XY}]$ are constructed as
\begin{align}
	\mathbf{P}^{\mathrm{LL}} &= \mathbf{R}_{+,0}\mathbf{P}\mathbf{R}_{+,0}^\dagger,
	& \mathbf{P}^{\mathrm{LS}} &= \mathbf{P}^{\mathrm{LL}}\mathbf{X}_0^\dagger,\\
	\mathbf{P}^{\mathrm{SL}} &= \mathbf{X}_0\mathbf{P}^{\mathrm{LL}},
	& \mathbf{P}^{\mathrm{SS}} &= \mathbf{X}_0\mathbf{P}^{\mathrm{LL}}\mathbf{X}_0^\dagger,\label{eq:x2c-density-blocks}
\end{align}
where $\mathbf{P}=[P_{\mu\nu}]$ is the spin-averaged SCF density matrix:
\begin{equation}
    \mathbf{P}=\frac{1}{2}\big(\mathbf{P}^\alpha+\mathbf{P}^\beta\big),\label{eq:spin-averaged-density}
\end{equation}
where $\mathbf{P}^\alpha=[P_{\mu\nu}^\alpha]$ and $\mathbf{P}^\beta=[P_{\mu\nu}^\beta]$ are the converged spin density matrices.
The antisymmetric two-electron spin\jux orbit integrals are defined by
\begin{equation}
	K_{\mu\nu,\kappa\lambda}^{i}
	=
	\sum_{jk}\varepsilon_{ijk}(\mu_j\nu|\kappa_k\lambda)
	=
	-K_{\kappa\lambda,\mu\nu}^{i}.
\end{equation}
Here, $\mu_j=\partial_j\mu$ denotes the derivative of the AO function $\mu$ with respect to the $j$-th Cartesian coordinate.
For the two-electron SOMF contribution, we employ a one-center screening of the AO integrals.\cite{2013-Li-Combining,2012-Li-Spin,2014-Li-Spin}

The total effective SOC matrix in the MO basis is therefore
\begin{equation}
	(E_{+,1})_{pq}+(F_{\mathrm{SO,2e}})_{pq}
	=
	\ii\sum_{j=x,y,z}\bm{\sigma}_j V_{pq}^j.
\end{equation}
The resulting $V_{pq}^{j}$ are the spatial SOC integrals used in \cref{sec:SOCSI}.
The Breit\jux Pauli (BP) limit is recovered formally by setting $\mathbf X_0=\mathbf R_{+,0}=\mathbf I$. The one-electron contribution then becomes $\mathbf E_{+,1}^{\mathrm{BP}}=\mathbf W^{\mathrm{sd}}/(4c^2)$, and $\mathbf F_{\mathrm{SO,2e}}$ gives the corresponding mean-field two-electron BP term\cite{2013-Li-Combining}. The Hamiltonian employed for each calculation is specified in \cref{eq:implementation}.

\section{Implementation and computational details}\label{eq:implementation}

\Cref{fig:workflow} shows how the response equations and SOC operators of \cref{sec:theory} are used in the calculation. \texttt{PySCF}\cite{2018-Sun-PySCF} evaluates the integrals and provides a high-spin ROKS reference with a nonrelativistic (NR) or sf-X2C Hamiltonian. From this reference, \texttt{XTDDFT}\cite{XTDDFT-GitHub} obtains spin-conserving and spin-flip-up states with X-TDA and spin-flip-down states with XSF-TDA.\cite{2026-Zhao-Spinadapted} We refer to this combined treatment as X(SF)-TDA. The reference orbitals and density matrix determine the SOC integrals, using BP for an NR reference or so-DKH1 for an sf-X2C reference. The two-electron contribution is treated by SOMF as described in \cref{sec:sfX2C+so-DKH1}. \texttt{XTDDFT} combines the spin-free energies and SOC matrix elements in the state-interaction matrix of \cref{sec:SOCSI}, including all spin projections of each selected multiplet.

\begin{figure}[!htbp]
    \centering
    \includegraphics[width=0.98\linewidth]{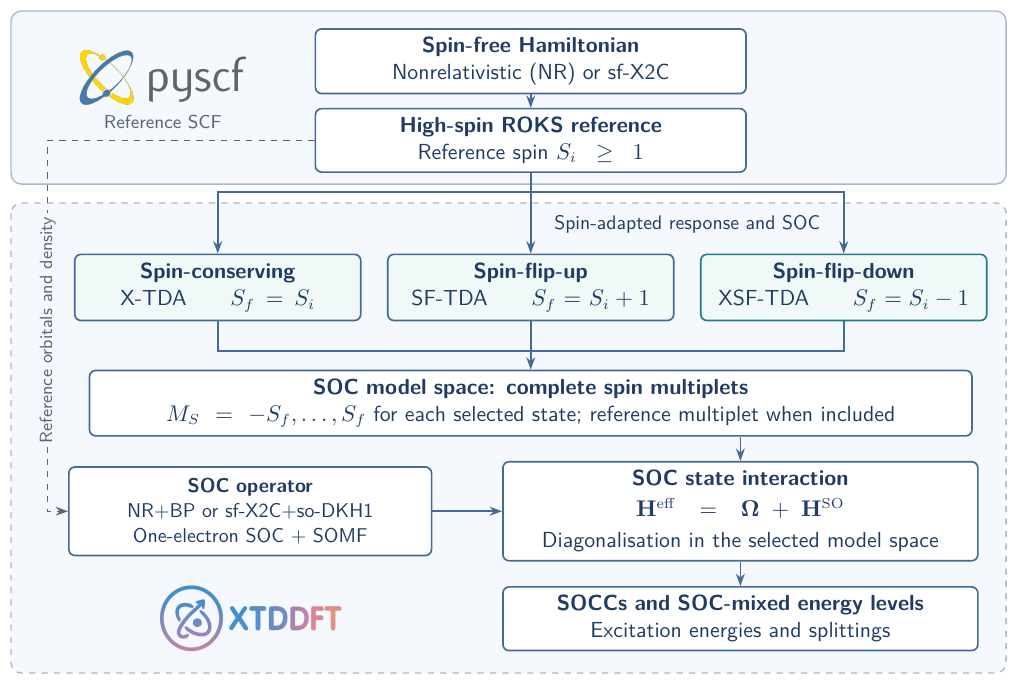}
    \caption{Computational workflow from a high-spin ROKS reference to spin--orbit coupling constants and SOC-mixed energy levels. In the spin-flip-up channel, SF-TDA yields spin-pure states from a high-spin ROKS reference, and X-TDA adds no correction to it.\cite{2010-Li-Spinadapted-I}}
    \label{fig:workflow}
\end{figure}

For the atomic $p^3$, diatomic $\pi^2$, and octahedral $5d^3$ benchmarks, we use PBE0\cite{pbe01999,pbe0adamo}/ANO-RCC-VTZP\cite{ano2003,Roos2005TransitionANO} with an sf-X2C ROKS reference and the so-DKH1 SOC operator. We run separate calculations with ALDA0 and MCOL in the spin-flip channels. Diagonalising the state-interaction matrix gives the levels used to obtain excitation energies and splittings. For the molecular and nitrogen-vacancy cluster coupling benchmarks, we use NR references and the BP SOC operator. We report the spin--orbit coupling constant (SOCC) for spin-free spatial states $I$ and $J$ as the Frobenius norm of their SOC block over all spin projections:
\begin{equation}
    \mathrm{SOCC}(I,J)
    = \sqrt{\sum_{M',M''}
    \left|\mel{\Psi_I^{S'M'}}{\hat{h}^{\mathrm{SO}}}{\Psi_J^{S''M''}}\right|^2}.
    \label{eq:socc}
\end{equation}

\Needspace{6\baselineskip}
In \cref{sec:results}, we compare the energies, splittings, and couplings with reference values. Statistics for the present calculations use the computed values before rounding. For each included row $n$, the signed error is $e_n=x_n^{\mathrm{calc}}-x_n^{\mathrm{ref}}$. Over $N_{\mathrm{data}}$ rows, the mean signed error is $\mathrm{MSE}=N_{\mathrm{data}}^{-1}\sum_n e_n$, the mean absolute error is $\mathrm{MAE}=N_{\mathrm{data}}^{-1}\sum_n|e_n|$, and the root mean square error is $\mathrm{RMSE}=(N_{\mathrm{data}}^{-1}\sum_n e_n^2)^{1/2}$.

\section{Results}\label{sec:results}

\subsection{Atomic \texorpdfstring{$p^3$}{p3} systems}

The lowest terms of the atomic $np^3$ configuration provide a benchmark for SOC within a single electronic configuration. As shown in \cref{fig:atom}, the spin-free \Sn{{}^2\mathit{D}} and \Sn{{}^2\mathit{P}} terms each yield two levels with $J=3/2,5/2$ and $J=1/2,3/2$, respectively. The \Sn{{}^4\mathit{S}} ground term gives one \Sn{{}^4\mathit{S}_{3/2}} level, which is lowered by SOC mixing with excited states of the same $J$. We follow Chibueze and Visscher\cite{rokstdasoc} in labelling these levels by their parent terms and in defining the two fine-structure intervals as $\Delta({}^2\mathit{D})=E({}^2\mathit{D}_{5/2})-E({}^2\mathit{D}_{3/2})$ and $\Delta({}^2\mathit{P})=E({}^2\mathit{P}_{3/2})-E({}^2\mathit{P}_{1/2})$.

For each of the nine species in \cref{tab:atom}, we started from a quartet ROKS reference and computed 20 roots in each of the spin-flip-down, spin-conserving, and spin-flip-up channels. \Cref{tab:atom} compares the four excitation energies from \Sn{{}^4\mathit{S}_{3/2}} and the two fine-structure intervals per species with NIST experimental values and ROKS-TDA-SOC/PBE0 results, both as tabulated by Chibueze and Visscher in Table~III.\cite{rokstdasoc,Kramida2023NIST} ALDA0 gives the lowest MAE over all 54 entries (\num{0.05}\,\eV).

\begin{figure}[!hbp]
    \centering
    \includegraphics[width=0.78\linewidth]{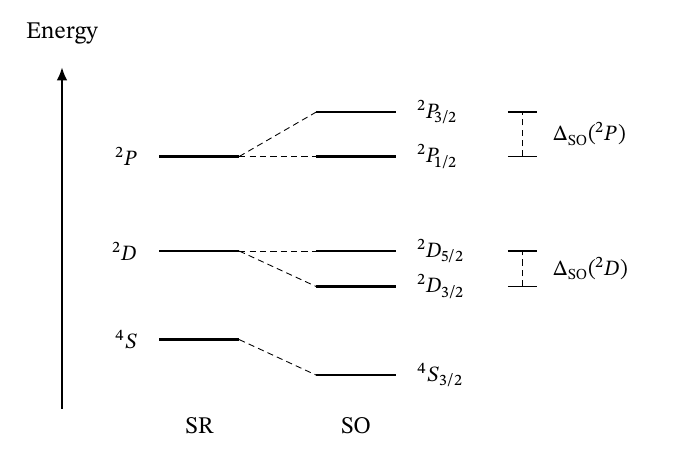}
    \caption{Correlation between the scalar-relativistic (SR) terms and the SOC-resolved levels of the atomic $p^3$ configuration. The intervals $\Delta_{\mathrm{SO}}({}^2\mathit{D})$ and $\Delta_{\mathrm{SO}}({}^2\mathit{P})$ in the diagram are listed as $\Delta({}^2\mathit{D})$ and $\Delta({}^2\mathit{P})$ in \cref{tab:atom}.}
    \label{fig:atom}
\end{figure}

\begin{table}[tbp]
    \centering
    \setlength{\tabcolsep}{2pt}
    \caption{Excitation energies (in \eV) for the \Sn{{}^4\mathit{S}_{3/2} \to ({}^2\mathit{D}_{3/2}, {}^2\mathit{D}_{5/2}, {}^2\mathit{P}_{1/2}, {}^2\mathit{P}_{3/2})} transitions in \ce{As}, \ce{Sb}, \ce{Bi}, \ce{Se+}, \ce{Te+}, \ce{Br^{2+}}, \ce{I^{2+}}, \ce{Kr^{3+}}, and \ce{Xe^{3+}}. The ALDA0 and multicollinear (MCOL) kernels were used in the spin-flip channels of X(SF)-TDA. Mean signed error: MSE; mean absolute error: MAE; root mean square error: RMSE. The statistics include all 54 listed rows, including the derived splittings.}
    \label{tab:atom}

    \begin{adjustbox}{max width=\linewidth}
    \begin{tabular}{@{}cccccc@{\hspace{8pt}}cccccc@{}}
        \hhline
        System & Level or interval & Exp.\cite{Kramida2023NIST} & ALDA0 & MCOL & ROKS-TDA-SOC\cite{rokstdasoc}
        & System & Level or interval & Exp.\cite{Kramida2023NIST} & ALDA0 & MCOL & ROKS-TDA-SOC\cite{rokstdasoc} \\
        \hline
        \multirow{6}{*}{\ce{As}}
        & \Sn{{}^2\mathit{D}_{3/2}} & \num{1.31} & \num{1.42} & \num{1.07} & \num{1.20}
        & \multirow{6}{*}{\ce{Br^{2+}}}
        & \Sn{{}^2\mathit{D}_{3/2}} & \num{1.86} & \num{1.94} & \num{1.54} & \num{1.67} \\
        & \Sn{{}^2\mathit{D}_{5/2}} & \num{1.35} & \num{1.46} & \num{1.10} & \num{1.24}
        & & \Sn{{}^2\mathit{D}_{5/2}} & \num{2.02} & \num{2.06} & \num{1.64} & \num{1.80} \\
        & \Sn{\Delta({}^2\mathit{D})} & \num{0.04} & \num{0.03} & \num{0.03} & \num{0.04}
        & & \Sn{\Delta({}^2\mathit{D})} & \num{0.16} & \num{0.13} & \num{0.10} & \num{0.13} \\
        & \Sn{{}^2\mathit{P}_{1/2}} & \num{2.25} & \num{2.36} & \num{2.37} & \num{2.21}
        & & \Sn{{}^2\mathit{P}_{1/2}} & \num{3.34} & \num{3.37} & \num{3.38} & \num{3.14} \\
        & \Sn{{}^2\mathit{P}_{3/2}} & \num{2.31} & \num{2.41} & \num{2.40} & \num{2.26}
        & & \Sn{{}^2\mathit{P}_{3/2}} & \num{3.54} & \num{3.55} & \num{3.53} & \num{3.33} \\
        & \Sn{\Delta({}^2\mathit{P})} & \num{0.06} & \num{0.05} & \num{0.04} & \num{0.05}
        & & \Sn{\Delta({}^2\mathit{P})} & \num{0.21} & \num{0.18} & \num{0.15} & \num{0.18} \\
        \hline
        \multirow{6}{*}{\ce{Sb}}
        & \Sn{{}^2\mathit{D}_{3/2}} & \num{1.06} & \num{1.15} & \num{0.91} & \num{0.98}
        & \multirow{6}{*}{\ce{I^{2+}}}
        & \Sn{{}^2\mathit{D}_{3/2}} & \num{1.45} & \num{1.48} & \num{1.23} & \num{1.30} \\
        & \Sn{{}^2\mathit{D}_{5/2}} & \num{1.22} & \num{1.31} & \num{1.03} & \num{1.13}
        & & \Sn{{}^2\mathit{D}_{5/2}} & \num{1.85} & \num{1.88} & \num{1.56} & \num{1.66} \\
        & \Sn{\Delta({}^2\mathit{D})} & \num{0.17} & \num{0.16} & \num{0.13} & \num{0.15}
        & & \Sn{\Delta({}^2\mathit{D})} & \num{0.40} & \num{0.39} & \num{0.33} & \num{0.37} \\
        & \Sn{{}^2\mathit{P}_{1/2}} & \num{2.03} & \num{2.06} & \num{2.07} & \num{1.94}
        & & \Sn{{}^2\mathit{P}_{1/2}} & \num{3.01} & \num{2.93} & \num{2.94} & \num{2.78} \\
        & \Sn{{}^2\mathit{P}_{3/2}} & \num{2.29} & \num{2.30} & \num{2.27} & \num{2.18}
        & & \Sn{{}^2\mathit{P}_{3/2}} & \num{3.67} & \num{3.57} & \num{3.53} & \num{3.42} \\
        & \Sn{\Delta({}^2\mathit{P})} & \num{0.26} & \num{0.24} & \num{0.20} & \num{0.23}
        & & \Sn{\Delta({}^2\mathit{P})} & \num{0.66} & \num{0.64} & \num{0.58} & \num{0.64} \\
        \hline
        \multirow{6}{*}{\ce{Bi}}
        & \Sn{{}^2\mathit{D}_{3/2}} & \num{1.42} & \num{1.42} & \num{1.29} & \num{1.26}
        & \multirow{6}{*}{\ce{Kr^{3+}}}
        & \Sn{{}^2\mathit{D}_{3/2}} & \num{2.11} & \num{2.15} & \num{1.75} & \num{1.87} \\
        & \Sn{{}^2\mathit{D}_{5/2}} & \num{1.91} & \num{1.92} & \num{1.70} & \num{1.68}
        & & \Sn{{}^2\mathit{D}_{5/2}} & \num{2.32} & \num{2.35} & \num{1.91} & \num{2.07} \\
        & \Sn{\Delta({}^2\mathit{D})} & \num{0.50} & \num{0.50} & \num{0.41} & \num{0.43}
        & & \Sn{\Delta({}^2\mathit{D})} & \num{0.21} & \num{0.20} & \num{0.16} & \num{0.20} \\
        & \Sn{{}^2\mathit{P}_{1/2}} & \num{2.69} & \num{2.61} & \num{2.65} & \num{2.44}
        & & \Sn{{}^2\mathit{P}_{1/2}} & \num{3.85} & \num{3.83} & \num{3.84} & \num{3.56} \\
        & \Sn{{}^2\mathit{P}_{3/2}} & \num{4.11} & \num{3.84} & \num{3.81} & \num{3.55}
        & & \Sn{{}^2\mathit{P}_{3/2}} & \num{4.14} & \num{4.11} & \num{4.08} & \num{3.85} \\
        & \Sn{\Delta({}^2\mathit{P})} & \num{1.43} & \num{1.24} & \num{1.17} & \num{1.12}
        & & \Sn{\Delta({}^2\mathit{P})} & \num{0.29} & \num{0.28} & \num{0.24} & \num{0.30} \\
        \hline
        \multirow{6}{*}{\ce{Se+}}
        & \Sn{{}^2\mathit{D}_{3/2}} & \num{1.63} & \num{1.70} & \num{1.33} & \num{1.46}
        & \multirow{6}{*}{\ce{Xe^{3+}}}
        & \Sn{{}^2\mathit{D}_{3/2}} & \num{1.64} & \num{1.68} & \num{1.43} & \num{1.49} \\
        & \Sn{{}^2\mathit{D}_{5/2}} & \num{1.71} & \num{1.77} & \num{1.38} & \num{1.53}
        & & \Sn{{}^2\mathit{D}_{5/2}} & \num{2.17} & \num{2.20} & \num{1.86} & \num{1.98} \\
        & \Sn{\Delta({}^2\mathit{D})} & \num{0.08} & \num{0.07} & \num{0.05} & \num{0.07}
        & & \Sn{\Delta({}^2\mathit{D})} & \num{0.53} & \num{0.52} & \num{0.43} & \num{0.49} \\
        & \Sn{{}^2\mathit{P}_{1/2}} & \num{2.86} & \num{2.90} & \num{2.91} & \num{2.71}
        & & \Sn{{}^2\mathit{P}_{1/2}} & \num{3.48} & \num{3.38} & \num{3.39} & \num{3.20} \\
        & \Sn{{}^2\mathit{P}_{3/2}} & \num{2.96} & \num{3.00} & \num{2.99} & \num{2.81}
        & & \Sn{{}^2\mathit{P}_{3/2}} & \num{4.42} & \num{4.28} & \num{4.23} & \num{4.12} \\
        & \Sn{\Delta({}^2\mathit{P})} & \num{0.11} & \num{0.10} & \num{0.08} & \num{0.10}
        & & \Sn{\Delta({}^2\mathit{P})} & \num{0.94} & \num{0.91} & \num{0.84} & \num{0.92} \\
        \hline
        \multirow{6}{*}{\ce{Te+}}
        & \Sn{{}^2\mathit{D}_{3/2}} & \num{1.27} & \num{1.32} & \num{1.07} & \num{1.13}
        & MSE & & & \num{0.00} & \num{-0.12} & \num{-0.14} \\
        & \Sn{{}^2\mathit{D}_{5/2}} & \num{1.54} & \num{1.59} & \num{1.28} & \num{1.38}
        & MAE & & & \num{0.05} & \num{0.14} & \num{0.14} \\
        & \Sn{\Delta({}^2\mathit{D})} & \num{0.27} & \num{0.26} & \num{0.21} & \num{0.25}
        & RMSE & & & \num{0.07} & \num{0.18} & \num{0.18} \\
        & \Sn{{}^2\mathit{P}_{1/2}} & \num{2.55} & \num{2.52} & \num{2.52} & \num{2.37}
        & & & & & & \\
        & \Sn{{}^2\mathit{P}_{3/2}} & \num{2.98} & \num{2.93} & \num{2.89} & \num{2.78}
        & & & & & & \\
        & \Sn{\Delta({}^2\mathit{P})} & \num{0.43} & \num{0.41} & \num{0.36} & \num{0.42}
        & & & & & & \\
        \hhline
    \end{tabular}
    \end{adjustbox}
    \end{table}

\FloatBarrier

\subsection{Diatomic \texorpdfstring{$\pi^2$}{pi2} systems}

The lowest $\pi^2$ configuration gives the spin-free terms \Sn{X\,{}^3\Sigma^-}, \Sn{a\,{}^1\Delta}, and \Sn{b\,{}^1\Sigma^+}. In the spectroscopic notation used in \cref{fig:soc_pic_1},\cite{rokstdasoc} the number following the state label is $\Omega$, the magnitude of the projection of the total electronic angular momentum onto the molecular axis. The superscript $+$ denotes even reflection symmetry for the $\Omega=0$ levels. The ground triplet gives the \Sn{X_1\,0^+} and \Sn{X_2\,1} levels. The levels labelled \Sn{a\,2} and \Sn{b\,0^+} correlate with the spin-free \Sn{a\,{}^1\Delta} and \Sn{b\,{}^1\Sigma^+} terms, respectively. SOC mixes the two $0^+$ components and lowers \Sn{X_1\,0^+} relative to \Sn{X_2\,1}. The energy difference between these two $\mathrm{X}$ levels is the ground-state zero-field splitting (ZFS) shown in \cref{fig:soc_pic_1}.

Starting from a triplet ROKS reference, we computed 20 roots per spin channel, using ALDA0 or MCOL for the spin-flip response. The bond lengths match those in Supplementary Table S1 of Chibueze and Visscher.\cite{rokstdasoc} \Cref{tab:diatomic} lists seven ground-state ZFS intervals and 14 electronic excitation energies, all relative to \Sn{X_1\,0^+}. The experimental and ROKS-TDA-SOC/PBE0 columns follow Table~IV of Chibueze and Visscher, who attribute the experimental values to Setzer and Fink.\cite{rokstdasoc,SETZER201428} The present ALDA0 and MCOL results broadly agree with the published ROKS-TDA-SOC/PBE0 values.\cite{rokstdasoc} The largest absolute difference between X(SF)-TDA/ALDA0 and ROKS-TDA-SOC/PBE0 is \num{0.06}\,\eV{} for \ce{SeO} \Sn{b\,0^+} (\num{1.47} versus \num{1.41}\,\eV). For X(SF)-TDA/MCOL versus ROKS-TDA-SOC/PBE0, the largest absolute difference is \num{0.13}\,\eV{} for \ce{SeO} \Sn{a\,2} (\num{0.50} versus \num{0.63}\,\eV). The protocols differ in the treatment of spin-flip-down states (XSF-TDA versus Q-SF-TDA), the exchange--correlation kernel used in the spin-flip response (ALDA0 or MCOL versus XALDA), the SOC operator (so-DKH1 with SOMF versus ZORA), and the basis set (ANO-RCC-VTZP versus Slater-type TZ2P).

\begin{figure}[!htbp]
    \centering
    \includegraphics[width=0.78\linewidth]{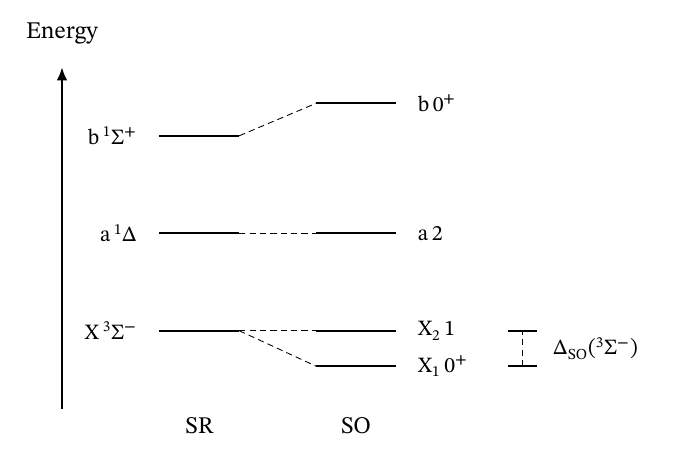}
    \caption{Correlation between the scalar-relativistic (SR) terms and SOC-resolved levels of the diatomic $\pi^2$ configuration. The interval $\Delta_{\mathrm{SO}}({}^3\Sigma^-)$ is the \Sn{X_1\,0^+}\ to \Sn{X_2\,1}\ zero-field splitting.}
    \label{fig:soc_pic_1}
\end{figure}

\begin{table}[!htbp]
    \centering
    \setlength{\tabcolsep}{2pt}
    \caption{Ground-state zero-field splittings and electronic excitation energies (in \eV) relative to \Sn{X_1\,0^+}. The \Sn{X_2\,1} rows give the zero-field splittings, and the \Sn{a\,2} and \Sn{b\,0^+} rows give electronic excitation energies. ALDA0 and MCOL denote the spin-flip kernels used with PBE0. The statistics include all 21 entries.}
    \label{tab:diatomic}

    \begin{adjustbox}{max width=\linewidth}
    \begin{tabular}{cccccc}
    \hhline
        Molecule & Final level & Experiment\cite{SETZER201428,rokstdasoc} & ALDA0 & MCOL & ROKS-TDA-SOC\cite{rokstdasoc}   \\ 
        \hline
        & \Sn{X_2\,1} & \num{0.02} & \num{0.02} & \num{0.02} & \num{0.02}   \\ 
        \ce{SeO} & \Sn{a\,2} & \num{0.67} & \num{0.64} & \num{0.50} & \num{0.63}   \\ 
        & \Sn{b\,0^+} & \num{1.20} & \num{1.47} & \num{1.51} & \num{1.41}   \\ 
        \hline
        & \Sn{X_2\,1} & \num{0.02} & \num{0.02} & \num{0.02} & \num{0.02}   \\ 
        \ce{SeS} & \Sn{a\,2} & \num{0.53} & \num{0.50} & \num{0.40} & \num{0.50}   \\ 
        & \Sn{b\,0^+} & \num{0.97} & \num{1.18} & \num{1.21} & \num{1.13}   \\ 
        \hline
        & \Sn{X_2\,1} & \num{0.06} & \num{0.05} & \num{0.05} & \num{0.06}   \\ 
        \ce{Se2} & \Sn{a\,2} & \num{0.53} & \num{0.52} & \num{0.42} & \num{0.51}  \\ 
        & \Sn{b\,0^+} & \num{0.99} & \num{1.18} & \num{1.20} & \num{1.13}   \\ 
        \hline
        & \Sn{X_2\,1} & \num{0.10} & \num{0.08} & \num{0.08} & \num{0.09}  \\ 
        \ce{TeO} & \Sn{a\,2} & \num{0.65} & \num{0.65} & \num{0.52} & \num{0.64}   \\ 
        & \Sn{b\,0^+} & \num{1.23} & \num{1.45} & \num{1.48} & \num{1.41}   \\ 
        \hline
        & \Sn{X_2\,1} & \num{0.10} & \num{0.08} & \num{0.08} & \num{0.09}   \\ 
        \ce{TeS} & \Sn{a\,2} & \num{0.55} & \num{0.54} & \num{0.44} & \num{0.53}   \\ 
        & \Sn{b\,0^+} & \num{1.05} & \num{1.22} & \num{1.24} & \num{1.18}   \\ 
        \hline
        & \Sn{X_2\,1} & \num{0.15} & \num{0.12} & \num{0.12} & \num{0.13}   \\ 
        \ce{TeSe} & \Sn{a\,2} & \num{0.57} & \num{0.57} & \num{0.48} & \num{0.56}   \\ 
        & \Sn{b\,0^+} & \num{1.09} & \num{1.25} & \num{1.26} & \num{1.21}   \\ 
        \hline
        & \Sn{X_2\,1} & \num{0.24} & \num{0.20} & \num{0.19} & \num{0.21}  \\ 
        \ce{Te2} & \Sn{a\,2} & \num{0.62} & \num{0.64} & \num{0.55} & \num{0.62}   \\ 
        & \Sn{b\,0^+} & \num{1.19} & \num{1.33} & \num{1.34} & \num{1.29}  \\ 
        \hline
        MSE & & & \num{0.06} & \num{0.03} & \num{0.04}   \\ 
        MAE & & & \num{0.07} & \num{0.12} & \num{0.06}   \\ 
        RMSE & & & \num{0.11} & \num{0.15} & \num{0.09}   \\ 
        \hhline
    \end{tabular}
    \end{adjustbox}
    \end{table}

\FloatBarrier

\subsection{Octahedral \texorpdfstring{$5d^{3}$}{5d3} systems}

The low-energy optical spectra of the octahedral $5d^3$ hexahalides \ce{IrF6}, \ce{OsCl6-}, \ce{ReCl6^{2-}}, and \ce{ReBr6^{2-}} arise from transitions within the $5d$ shell. Before SOC is included, the relevant states are the \Sn{{}^4A_{2g}} ground state and the \Sn{{}^2E_g}, \Sn{{}^2T_{1g}}, and \Sn{{}^2T_{2g}} excited states. \Cref{fig:soc_pic_2} uses the octahedral double-group labels of Chibueze and Visscher.\cite{rokstdasoc} The \Sn{0\,\Gamma_{8g}} ground level correlates with \Sn{{}^4A_{2g}}. The two levels derived from \Sn{{}^2T_{2g}} define the splitting \Sn{\Delta({}^2T_{2g})}, measured from \Sn{1\,\Gamma_{7g}} to \Sn{3\,\Gamma_{8g}}.

We used the metal--halide distances in Supplementary Table~S2 of Chibueze and Visscher,\cite{rokstdasoc} who cite Kimura et al.\ for \ce{IrF6},\cite{kimura1968} Kim et al.\ for \ce{OsCl6-},\cite{kim1984} and Jenkins and Pratt for the two rhenium complexes.\cite{emeleus1960advances} For each complex, we started from a quartet sf-X2C ROKS reference at the PBE0/ANO-RCC-VTZP level and computed 20 roots per spin channel, using ALDA0 or MCOL for the spin-flip response. The SOC model space also included the reference quartet. The published ROKS-TDA-SOC calculation used eight excited doublet roots in addition to the ground multiplet.\cite{rokstdasoc} Against experiment, the MAEs over the 24 entries in \cref{tab:octahedral} are \num{0.04}, \num{0.09}, and \num{0.11}\,\eV{} for X(SF)-TDA/ALDA0, X(SF)-TDA/MCOL, and ROKS-TDA-SOC/PBE0, respectively. X(SF)-TDA/MCOL underestimates the three lowest excitation energies in each complex, while ROKS-TDA-SOC/PBE0 underestimates all 20 excitation energies.

\begin{figure}[!htbp]
    \centering
    \includegraphics[width=0.78\linewidth]{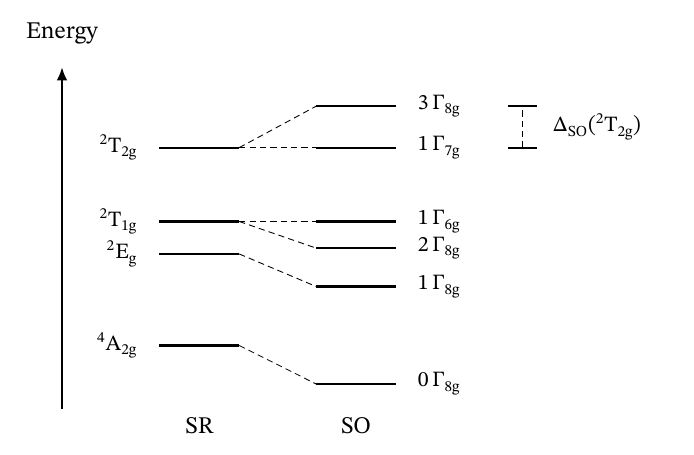}
    \caption{Correlation between the scalar-relativistic terms and the SOC-resolved levels of octahedral $5d^3$ complexes. The interval $\Delta_{\mathrm{SO}}({}^2\mathrm{T}_{2\mathrm{g}})$ in the diagram is listed as \Sn{\Delta({}^2T_{2g})} in \cref{tab:octahedral}.}
    \label{fig:soc_pic_2}
\end{figure}

\begin{table}[htbp]
    \centering
    \setlength{\tabcolsep}{10pt}
    \caption{Excitation energies from the \Sn{0\,\Gamma_{8g}} ground level and the \Sn{\Delta({}^2T_{2g})} splitting (in \eV) for four octahedral $5d^3$ complexes. ALDA0 and MCOL denote the spin-flip kernels used with PBE0. The statistics include 20 excitation energies and four splittings. The experimental and ROKS-TDA-SOC/PBE0 values are from Table~V of Chibueze and Visscher.\cite{rokstdasoc}}
    \label{tab:octahedral}

    \begin{adjustbox}{max width=\linewidth}
    \begin{tabular}{cccccc}
    \hhline
        Complex & Level or interval & Experiment\cite{webb1979ligand,preetz1983darstellung,flint1981high} & ALDA0 & MCOL & ROKS-TDA-SOC\cite{rokstdasoc}  \\ 
        \hline
        \ce{IrF6} & \Sn{1\,\Gamma_{8g}} & \num{0.78} & \num{0.80} & \num{0.67} & \num{0.67}   \\ 
        & \Sn{2\,\Gamma_{8g}} & \num{1.03} & \num{1.01} & \num{0.86} & \num{0.89}   \\ 
        & \Sn{1\,\Gamma_{6g}} & \num{1.10} & \num{1.08} & \num{0.93} & \num{0.96}   \\ 
        & \Sn{1\,\Gamma_{7g}} & \num{1.53} & \num{1.58} & \num{1.57} & \num{1.43}   \\ 
        & \Sn{3\,\Gamma_{8g}} & \num{1.88} & \num{1.89} & \num{1.86} & \num{1.77}   \\ 
        & \Sn{\Delta({}^2T_{2g})} & \num{0.35} & \num{0.31} & \num{0.28} & \num{0.34}   \\ 
        \hline
        \ce{OsCl6-} & \Sn{1\,\Gamma_{8g}} & \num{0.72} & \num{0.76} & \num{0.63} & \num{0.62}  \\ 
        & \Sn{2\,\Gamma_{8g}} & \num{0.94} & \num{0.93} & \num{0.77} & \num{0.80}   \\ 
        & \Sn{1\,\Gamma_{6g}} & \num{0.97} & \num{0.96} & \num{0.80} & \num{0.83}   \\ 
        & \Sn{1\,\Gamma_{7g}} & \num{1.35} & \num{1.41} & \num{1.40} & \num{1.27}   \\ 
        & \Sn{3\,\Gamma_{8g}} & \num{1.63} & \num{1.66} & \num{1.62} & \num{1.54}  \\ 
        & \Sn{\Delta({}^2T_{2g})} & \num{0.28} & \num{0.25} & \num{0.23} & \num{0.28}  \\ 
        \hline
        \ce{ReCl6^{2-}} & \Sn{1\,\Gamma_{8g}} & \num{0.94} & \num{1.04} & \num{0.84} & \num{0.82}   \\ 
        & \Sn{2\,\Gamma_{8g}} & \num{1.10} & \num{1.20} & \num{0.97} & \num{0.97}   \\ 
        & \Sn{1\,\Gamma_{6g}} & \num{1.16} & \num{1.23} & \num{0.98} & \num{0.98}  \\ 
        & \Sn{1\,\Gamma_{7g}} & \num{1.72} & \num{1.76} & \num{1.76} & \num{1.58}   \\ 
        & \Sn{3\,\Gamma_{8g}} & \num{1.90} & \num{2.00} & \num{1.96} & \num{1.79}   \\ 
        & \Sn{\Delta({}^2T_{2g})} & \num{0.18} & \num{0.24} & \num{0.20} & \num{0.22}   \\ 
        \hline
        \ce{ReBr6^{2-}} & \Sn{1\,\Gamma_{8g}} & \num{0.92} & \num{0.97} & \num{0.79} & \num{0.78}   \\ 
        & \Sn{2\,\Gamma_{8g}} & \num{1.09} & \num{1.14} & \num{0.92} & \num{0.94}   \\ 
        & \Sn{1\,\Gamma_{6g}} & \num{1.13} & \num{1.16} & \num{0.94} & \num{0.95}  \\ 
        & \Sn{1\,\Gamma_{7g}} & \num{1.63} & \num{1.66} & \num{1.67} & \num{1.51}   \\ 
        & \Sn{3\,\Gamma_{8g}} & \num{1.85} & \num{1.91} & \num{1.89} & \num{1.75}  \\ 
        & \Sn{\Delta({}^2T_{2g})} & \num{0.22} & \num{0.25} & \num{0.22} & \num{0.24}   \\ 
        \hline
        MSE & & & \num{0.03} & \num{-0.07} & \num{-0.10}   \\ 
        MAE & & & \num{0.04} & \num{0.09} & \num{0.11}   \\ 
        RMSE & & & \num{0.05} & \num{0.11} & \num{0.12}   \\ 
        \hhline
    \end{tabular}
    \end{adjustbox}
    \end{table}

\FloatBarrier

\subsection{SOCCs in formaldehyde, acetone, and biacetyl}

We compare spin--orbit coupling constants (SOCCs) for formaldehyde, acetone, and biacetyl (BIA) with EOM-EE-CCSD/SOMF reference values.\cite{eomeeccsd2022,carreras2020calculation} We used the fixed geometries reported by Gao et al.\ for formaldehyde and acetone ($\omega$B97XD/TZVP)\cite{gao2017evaluation,chai2008long,schafer1992fully,schafer1994fully} and by Carreras et al.\ for BIA (B3LYP/cc-pVDZ).\cite{carreras2020calculation} Both methods used B3LYP\cite{becke1993,lee1988,stephens1994}/cc-pVTZ\cite{Dunning1989ccpVnZ} and the BP operator with SOMF. Conventional TDA used a closed-shell RKS reference. X(SF)-TDA used a triplet ROKS reference. We computed the singlets with spin-flip-down XSF-TDA using ALDA0 and MCOL. The triplet states came from the reference and the spin-conserving response.

We matched states across methods by orbital character using the frontier orbitals shown in \cref{fig:orbitals}. For formaldehyde and acetone, the selected excited singlet is $\mathrm{S}_1$ ($n\pi^*$), and the triplets are $\mathrm{T}_1$ ($n\pi^*$) and $\mathrm{T}_2$ ($\pi\pi^*$). For BIA, the $n\pi^*$ and $n^{\prime}\pi^*$ singlets are $\mathrm{S}_1$ and $\mathrm{S}_2$ in both methods, while the selected $\pi\pi^*$ singlet is $\mathrm{S}_9$ in conventional TDA, $\mathrm{S}_5$ with MCOL, and $\mathrm{S}_8$ with ALDA0. We matched the states from the two spin-flip kernels by the overlap of their response vectors in the common ROKS orbital basis. The BIA comparison includes three triplets of $n\pi^*$, $n^{\prime}\pi^*$, and $\pi\pi^*$ character. The ground-state label GS denotes the lowest singlet.

\Needspace{6\baselineskip}
The MAEs relative to EOM-EE-CCSD/SOMF in \cref{tab:carbonyl-socc} are \num{1.26}, \num{1.21}, and \num{1.18}\,\cm{} with ALDA0 and \num{1.23}, \num{1.24}, and \num{0.95}\,\cm{} with MCOL, for formaldehyde, acetone, and BIA, respectively. The conventional TDA MAEs are \num{1.71}, \num{1.42}, and \num{2.75}\,\cm{}. Over the four entries each for formaldehyde and acetone, the two X(SF)-TDA kernels give similar MAEs. In BIA, MCOL gives the smaller MAE over the 12 entries. For the \({}^1\pi\pi^*/{}^3n\pi^*\) pair, ALDA0 and MCOL give \num{38.65} and \num{39.47}\,\cm{}, respectively, compared with \num{20.37}\,\cm{} from conventional TDA and \num{44.19}\,\cm{} from EOM-EE-CCSD/SOMF. Kotaru et al.\ reported a B3LYP/TDA/SOMF value of \num{21.72}\,\cm{} and identified configuration mixing in the $\mathrm{S}_9$ singlet.\cite{eomeeccsd2022} In our TDA calculation, the $21\to24$ and $23\to27$ configurations contribute approximately 42.6\% and 34.4\%, respectively. The MCOL $\mathrm{S}_5$ state has a dominant $21\alpha\to23\beta$ contribution (94.87\%) in the spin-flip representation.

\begin{figure}[!hbp]
    \centering
    \includegraphics[width=0.90\linewidth]{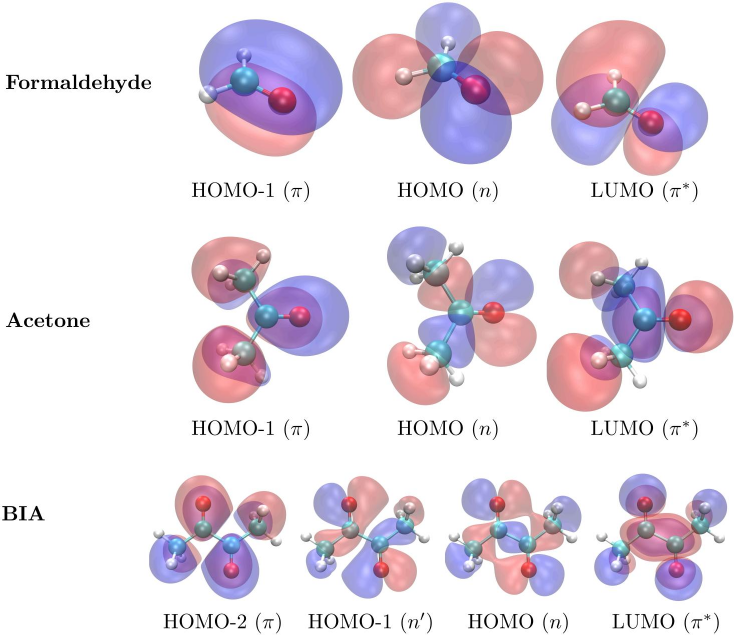}
    \caption{Frontier restricted Kohn\jux Sham (RKS) orbitals of formaldehyde, acetone, and biacetyl (BIA) at B3LYP/cc-pVTZ. The corresponding ROKS orbitals have similar shapes.}
    \label{fig:orbitals}
\end{figure}

\begin{table}[!htbp]
    \centering
    \caption{Spin--orbit coupling constants (\cm) for formaldehyde, acetone, and biacetyl. The formaldehyde MRSF-TDA values are from Supplementary Table~S9 of Ref.~\cite{mrsf2026} (BHHLYP/cc-pVTZ, omitting core--virtual contributions in the SOC evaluation). Dashes indicate values not reported in Ref.~\cite{mrsf2026}.}
    \label{tab:carbonyl-socc}
    \begin{adjustbox}{max width=\linewidth}
    \begin{tabular}{@{}lccccc@{}}
        \toprule
        & & \multicolumn{2}{c}{X(SF)-TDA} & & \\
        \cmidrule(lr){3-4}
        State pair & EOM-EE-CCSD\cite{eomeeccsd2022} & ALDA0 & MCOL & MRSF-TDA\cite{mrsf2026} & TDA \\
        \midrule
        \multicolumn{6}{@{}l}{\textbf{Formaldehyde}} \\
        $\mathrm{GS}/{}^3n\pi^*$ & \num{61.41} & \num{59.80} & \num{59.32} & \num{56.90} & \num{62.88} \\
        $\mathrm{GS}/{}^3\pi\pi^*$ & \num{0.00} & \num{0.00} & \num{0.00} & \num{0.00} & \num{0.00} \\
        ${}^1n\pi^*/{}^3n\pi^*$ & \num{0.00} & \num{0.00} & \num{0.00} & \num{0.00} & \num{0.00} \\
        ${}^1n\pi^*/{}^3\pi\pi^*$ & \num{51.48} & \num{54.91} & \num{54.31} & \num{38.85} & \num{46.10} \\
        \midrule
        \multicolumn{6}{@{}l}{\textbf{Acetone}} \\
        $\mathrm{GS}/{}^3n\pi^*$ & \num{59.28} & \num{57.06} & \num{56.62} & \textemdash{} & \num{59.67} \\
        $\mathrm{GS}/{}^3\pi\pi^*$ & \num{0.24} & \num{0.37} & \num{0.39} & \textemdash{} & \num{0.29} \\
        ${}^1n\pi^*/{}^3n\pi^*$ & \num{0.05} & \num{0.11} & \num{0.15} & \textemdash{} & \num{0.05} \\
        ${}^1n\pi^*/{}^3\pi\pi^*$ & \num{50.57} & \num{53.00} & \num{52.63} & \textemdash{} & \num{45.32} \\
        \midrule
        \multicolumn{6}{@{}l}{\textbf{Biacetyl (BIA)}} \\
        $\mathrm{GS}/{}^3n\pi^*$ & \num{0.00} & \num{0.00} & \num{0.00} & \textemdash{} & \num{0.00} \\
        $\mathrm{GS}/{}^3n^\prime\pi^*$ & \num{85.79} & \num{82.49} & \num{82.84} & \textemdash{} & \num{82.70} \\
        $\mathrm{GS}/{}^3\pi\pi^*$ & \num{0.00} & \num{0.00} & \num{0.00} & \textemdash{} & \num{0.00} \\
        ${}^1n\pi^*/{}^3n\pi^*$ & \num{0.17} & \num{0.83} & \num{0.76} & \textemdash{} & \num{0.63} \\
        ${}^1n\pi^*/{}^3n^\prime\pi^*$ & \num{0.00} & \num{0.00} & \num{0.00} & \textemdash{} & \num{0.00} \\
        ${}^1n\pi^*/{}^3\pi\pi^*$ & \num{51.84} & \num{48.39} & \num{48.92} & \textemdash{} & \num{46.72} \\
        ${}^1n^\prime\pi^*/{}^3n\pi^*$ & \num{0.00} & \num{0.00} & \num{0.00} & \textemdash{} & \num{0.00} \\
        ${}^1n^\prime\pi^*/{}^3n^\prime\pi^*$ & \num{0.02} & \num{1.18} & \num{0.13} & \textemdash{} & \num{0.46} \\
        ${}^1n^\prime\pi^*/{}^3\pi\pi^*$ & \num{0.00} & \num{0.00} & \num{0.00} & \textemdash{} & \num{0.00} \\
        ${}^1\pi\pi^*/{}^3n\pi^*$ & \num{44.19} & \num{38.65} & \num{39.47} & \textemdash{} & \num{20.37} \\
        ${}^1\pi\pi^*/{}^3n^\prime\pi^*$ & \num{0.00} & \num{0.00} & \num{0.00} & \textemdash{} & \num{0.00} \\
        ${}^1\pi\pi^*/{}^3\pi\pi^*$ & \num{0.13} & \num{0.06} & \num{0.02} & \textemdash{} & \num{0.22} \\
        \bottomrule
    \end{tabular}
    \end{adjustbox}
\end{table}

\FloatBarrier

\subsection{SOCCs in selected diradicals}

We assess singlet--triplet SOCCs in systems where the singlet can have substantial diradical character, which is difficult to describe from a single closed-shell determinant.\cite{singlet-triplet,spin-flip-krylov} \Cref{tab:diradicals} identifies the state pair for each species. For \ce{CH2}, \ce{NH2+}, \ce{SiH2}, and \ce{PH2+}, we use the \Sn{{}^{3}B_2} label of the reference benchmarks.\cite{sfccsd2016,mrsf2026} The same triplet is labelled \Sn{{}^{3}B_1} in the PySCF frame. Interchanging the two axes perpendicular to the molecular twofold axis maps one label onto the other. For each species, conventional TDA and X(SF)-TDA used the same fixed geometry, B3LYP functional, and BP operator with SOMF.

Conventional TDA overestimates all seven couplings relative to EOM-SF-CCSD/\allowbreak{}SOMF, with an MAE of \num{23.90}\,\cm{}. The MAEs for X(SF)-TDA are \num{9.18}\,\cm{} with ALDA0 and \num{6.66}\,\cm{} with MCOL, compared with \num{7.23}\,\cm{} for MRSF-TDA/BHHLYP.\cite{mrsf2026} ALDA0 gives larger SOCCs than MCOL for all seven species. MCOL is closer to the EOM-SF-CCSD/SOMF reference in six cases. The exception is \ce{NH2+}, for which ALDA0 and MCOL give \num{17.53} and \num{12.93}\,\cm{}, respectively, compared with \num{18.26}\,\cm{} from EOM-SF-CCSD/SOMF.

\begin{table}[!hbp]
    \centering
    \setlength{\tabcolsep}{5pt}
    \caption{SOCCs (\cm) for \Sn{{}^{1}A_1}/\Sn{{}^{3}B_2} in \ce{CH2}, \ce{NH2+}, \ce{SiH2}, and \ce{PH2+}, \Sn{{}^{1}\Sigma^+}/\Sn{{}^{3}\Pi} in \ce{BH}, and \Sn{1^{1}A^{\prime}}/\Sn{1^{3}A^{\prime\prime}} in \ce{HSiF} and \ce{HSiCl}. The present B3LYP calculations use cc-pVTZ, except for the non-H atoms in \ce{BH}, \ce{HSiF}, and \ce{HSiCl}, which use cc-pCVTZ.\cite{Dunning1989ccpVnZ,Woon1993SecondRow,Woon1995CoreValence,Peterson2002CoreValence} The two X(SF)-TDA columns use ALDA0 and MCOL. The SiH$_2$ MCOL value was confirmed with PySCF 2.15.1 (\num{69.67538}\,\cm{}). MRSF-TDA/BHHLYP (no CV) values are from Table~XI and Supplementary Table~S8 of Ref.~\cite{mrsf2026}. The EOM-SF-CCSD/SOMF references are tabulated in Tables~V and VI of Ref.~\cite{eomeeccsd2022} from Refs.~\cite{sfccsd2016,epifanovsky2015spin}.}
    \label{tab:diradicals}

    \begin{adjustbox}{max width=\linewidth}
    \begin{tabular}{lccccc}
    \hhline
        & & \multicolumn{2}{c}{X(SF)-TDA} & & \\
        \cmidrule(lr){3-4}
        Species & EOM-SF-CCSD\cite{eomeeccsd2022} & ALDA0 & MCOL & MRSF-TDA\cite{mrsf2026} & TDA \\ 
        \hline
        \ce{CH2} & \num{10.86} & \num{12.48} & \num{10.26} & \num{12.76} & \num{19.36} \\
        \ce{NH2+} & \num{18.26} & \num{17.53} & \num{12.93} & \num{24.31} & \num{55.39} \\
        \ce{SiH2} & \num{56.74} & \num{73.88} & \num{69.68} & \num{70.65} & \num{86.07} \\
        \ce{PH2+} & \num{119.97} & \num{144.93} & \num{135.73} & \num{143.23} & \num{173.42} \\
        \ce{BH} & \num{4.10} & \num{5.16} & \num{4.85} & \num{4.66} & \num{6.03} \\
        \ce{HSiF} & \num{78.28} & \num{85.91} & \num{83.12} & \num{78.59} & \num{94.01} \\
        \ce{HSiCl} & \num{108.43} & \num{119.56} & \num{114.84} & \num{103.78} & \num{129.66} \\
        MSE & & \num{8.97} & \num{4.97} & \num{5.91} & \num{23.90} \\
        MAE & & \num{9.18} & \num{6.66} & \num{7.23} & \num{23.90} \\
        \hhline
    \end{tabular}
    \end{adjustbox}
    \end{table}

\FloatBarrier

\subsection{SOCCs in nitrogen-vacancy centres}

The negatively charged nitrogen-vacancy (\ce{NV-}) centre in diamond consists of a substitutional nitrogen atom next to a vacancy. In ideal \Sn{C_{3v}} symmetry, its ground state is the triplet \Sn{{}^{3}A_2}.\cite{gali2019ab} To examine the low-lying singlets and triplets, we used the four \Sn{{}^{3}A_2} geometries optimised by Benedek et al.\ at the SS-CASSCF(6e,4o)/\allowbreak\mbox{cc-pVDZ} level.\cite{benedek2025accurate} The clusters \ce{C15H36N-}, \ce{C39H60N-}, \ce{C81H108N-}, and \ce{C145H148N-} are shown in \cref{fig:nv}. We used B3LYP/cc-pVDZ and a common triplet ROKS reference for each cluster. XSF-TDA/MCOL supplies the singlets, and spin-conserving \mbox{X-TDA} supplies the excited triplets. The calculations detect \Sn{C_s} symmetry for models 1 and 2 and \Sn{C_1} symmetry for models 3 and 4. We use \Sn{A_1}, \Sn{A_2}, and \Sn{E} as parent-state labels of the ideal \Sn{C_{3v}} centre. The subscripts $a$ and $b$ order the two candidate components of an \Sn{E} state by increasing spin-free energy within each calculation. In model 3, we selected two triplet roots for the \Sn{{}^{3}E} pair. Their energy difference is smaller than \num{0.01}\,\eV{}.

\Cref{tab:nv_energy} compares spin-free excitation energies from the \Sn{{}^{3}A_2} reference with the SA-CASSCF(6e,4o)-NEVPT2/cc-pVDZ results of Benedek et al.\ at the same geometries.\cite{benedek2025accurate} The ordering \Sn{{}^{1}E_a}, \Sn{{}^{1}A_1}, \Sn{{}^{3}E_a} agrees with their results for all four clusters. The \Sn{{}^{1}E_a} energies are lower by \num{0.06}--\num{0.14}\,\eV{}. The \Sn{{}^{1}A_1} energy is lower by \num{0.05}\,\eV{} in model 1 and higher by \num{0.08}--\num{0.22}\,\eV{} in models 2--4. The largest deviation is \num{0.32}\,\eV{} for the selected \Sn{{}^{3}E_a} component of model 4.

We obtained the SOCC reference values for models 1 and 2 with \mbox{SA-CASSCF}(6e,4o) and the \mbox{cc-pVDZ} basis in ORCA 6.1.0.\cite{RN269,RN176} The state average assigns a total weight of 0.5 to five triplet roots and 0.5 to eight singlet roots. ORCA evaluates the SOC matrix elements between these \mbox{SA-CASSCF} states with a SOMF operator that uses RI for the Coulomb term and an AMFI-type exchange term.\cite{RN33,neese2005somf} The X(SF)-TDA calculations use BP with one-centre SOMF.

\Cref{tab:nv_socc} compares the SOCCs. Across the four clusters, the X(SF)-TDA coupling of the \Sn{{}^{3}A_2} reference to the selected \Sn{{}^{1}E_a} component ranges from \num{0.44} to \num{0.58}\,\cm{}, and its coupling to \Sn{{}^{1}A_1} ranges from \num{4.48} to \num{5.16}\,\cm{}. In model 2, these pairs give \num{0.47} and \num{4.48}\,\cm{} with X(SF)-TDA and \num{0.56} and \num{1.63}\,\cm{} with \mbox{SA-CASSCF}/SOMF, respectively. Overall, X(SF)-TDA gives SOCCs in qualitative agreement with the SA-CASSCF/SOMF benchmarks.

\begin{figure}
    \centering
    \begin{tabular}{cc}
         \includegraphics[width=0.36\linewidth]{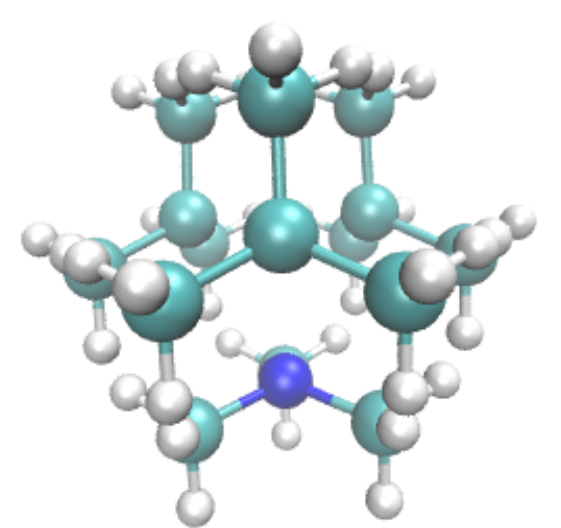} &  \includegraphics[width=0.36\linewidth]{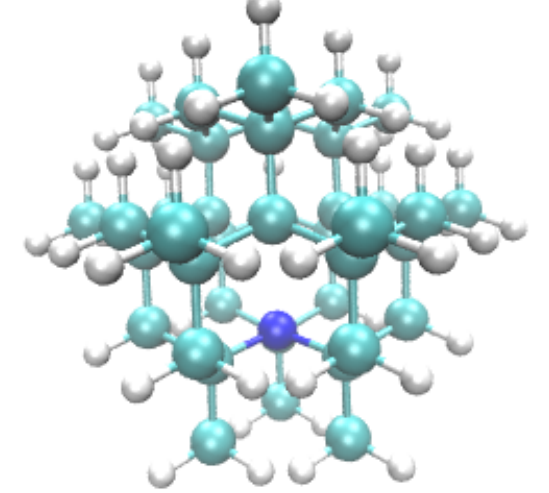} \\
         Model 1 & Model 2\\
         \includegraphics[width=0.36\linewidth]{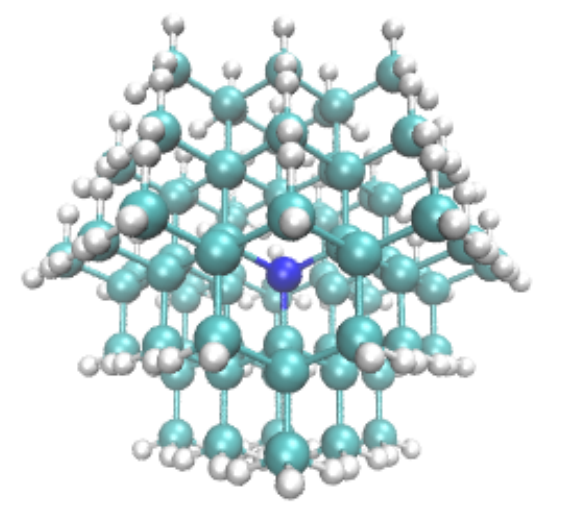} &  \includegraphics[width=0.36\linewidth]{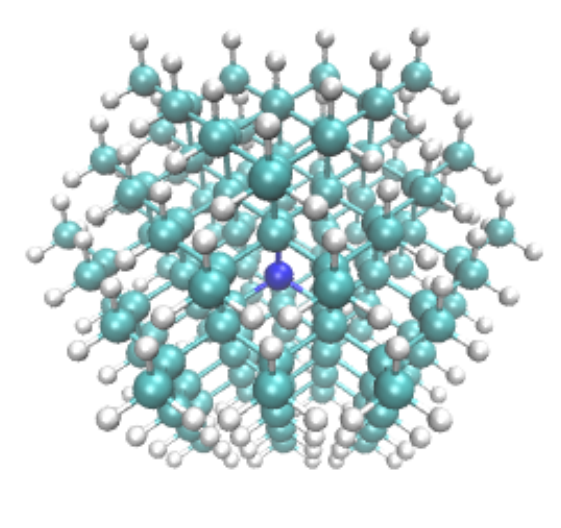}\\
         Model 3 & Model 4
    \end{tabular}
    \caption{Molecular structures of the four \ce{NV-} cluster models.\cite{benedek2025accurate}}
    \label{fig:nv}
\end{figure}

\begin{table}[!ht]
    \centering
    \caption{Spin-free excitation energies (\eV) relative to \Sn{{}^{3}A_2} at B3LYP/cc-pVDZ. Singlets are from XSF-TDA/MCOL and excited triplets from spin-conserving X-TDA. \Sn{E_a} denotes the lower component of the selected pair. Parenthesised values are SA-CASSCF(6e,4o)-NEVPT2/cc-pVDZ energies at the \Sn{{}^{3}A_2} geometry from Supplementary Table~1 of Ref.~\cite{benedek2025accurate}.}
    \label{tab:nv_energy}

    \begin{adjustbox}{max width=\linewidth}
    \begin{tabular}{ccccc}
        \hhline
        State & Model 1 & Model 2 & Model 3 & Model 4 \\
        \hline
        \Sn{{}^{1}E_a} & \num{0.44} (\num{0.58}) & \num{0.49} (\num{0.59}) & \num{0.49} (\num{0.56}) & \num{0.50} (\num{0.56}) \\
        \Sn{{}^{1}A_{1}} & \num{1.68} (\num{1.73}) & \num{1.83} (\num{1.75}) & \num{1.77} (\num{1.62}) & \num{1.82} (\num{1.60}) \\
        \Sn{{}^{3}E_a} & \num{2.20} (\num{2.15}) & \num{2.46} (\num{2.24}) & \num{2.41} (\num{2.19}) & \num{2.50} (\num{2.18}) \\
        \hhline
    \end{tabular}
    \end{adjustbox}
    \end{table}

\begin{table}[htbp]
    \centering
    \caption{Spatial-component SOCCs (\cm) of \ce{NV-} clusters from X(SF)-TDA/MCOL and SA-CASSCF(6e,4o)/SOMF (parentheses), using cc-pVDZ. \Sn{E_a} denotes the lower component of the selected pair within each calculation. The \Sn{{}^{3}E_a}/\Sn{{}^{3}E_a} row gives the spin block within one spatial component.}
    \label{tab:nv_socc}

    \begin{adjustbox}{max width=\linewidth}
    \begin{tabular}{ccccc}
        \hhline
        States & Model 1 & Model 2 & Model 3 & Model 4 \\
        \hline
        \Sn{{}^{1}E_a/{}^{3}A_{2}} & \num{0.58} (\num{0.62}) & \num{0.47} (\num{0.56}) & \num{0.53} & \num{0.44} \\
        \Sn{{}^{1}E_a/{}^{3}E_a} & \num{2.32} (\num{1.71}) & \num{2.03} (\num{1.22}) & \num{3.02} & \num{2.08} \\
        \Sn{{}^{1}A_{1}/{}^{3}A_{2}} & \num{5.16} (\num{2.57}) & \num{4.48} (\num{1.63}) & \num{4.87} & \num{4.79} \\
        \Sn{{}^{1}A_{1}/{}^{3}E_a} & \num{2.82} (\num{0.70}) & \num{2.29} (\num{0.27}) & \num{3.78} & \num{2.43} \\
        \Sn{{}^{3}A_{2}/{}^{3}A_{2}} & \num{0.00} (\num{0.00}) & \num{0.00} (\num{0.00}) & \num{0.00} & \num{0.00} \\
        \Sn{{}^{3}A_{2}/{}^{3}E_a} & \num{3.09} (\num{2.50}) & \num{2.86} (\num{1.78}) & \num{3.08} & \num{2.92} \\
        \Sn{{}^{3}E_a/{}^{3}E_a} & \num{0.00} (\num{0.00}) & \num{0.00} (\num{0.00}) & \num{0.00} & \num{0.00} \\
        \hhline
    \end{tabular}
    \end{adjustbox}
    \end{table}

\FloatBarrier
\section{Conclusion}\label{sec:conclusion}

We extended our spin-adapted open-shell TD-DFT--SOC framework\cite{2013-Li-Combining} to include spin-flip-down states from XSF-TDA. The state-interaction treatment combines these states with spin-conserving and spin-flip-up X-TDA states from a common high-spin ROKS reference. Spin-tensor reconstruction yields SOC matrix elements for all spin projections of the selected multiplets.

The benchmarks show that the framework describes spin--orbit-mixed excitation energies and fine-structure splittings and reduces overall errors in singlet--triplet SOCCs relative to conventional TDA for the carbonyl compounds and diradicals studied. For the \ce{NV-} clusters, the ordering of the selected low-lying states agrees with SA-CASSCF-NEVPT2. The SOCCs involving the ground triplet follow the same qualitative trends as the available SA-CASSCF/SOMF benchmarks.

Building on TD-DFT formulations of nonadiabatic derivative couplings (NACs),\cite{send2010nac,li2014nac,zhang2015nac,ou2015nac} the next step is to combine NACs and excited-state gradients with the present SOC treatment to study competition between internal conversion and intersystem crossing after photoexcitation. A periodic formulation would allow us to study how these nonradiative pathways compete with emission during the optical cycle of a spin defect such as \ce{NV-} in diamond.\cite{gali2019ab,jin2025intersystem,wolfowicz2021guidelines}

\par\endgroup

\ack{This work was supported by the Quantum Science and Technology-National Science and Technology Major Project (2023ZD0300200) and the Fundamental Research Funds for the Central Universities.}

\data{The calculation inputs, scripts, output logs, and numerical matrices are available in the \href{https://github.com/andyW296/xsf_tda_soc/tree/554bcd08bd9893f8633fcceaf41b2e837745a49e}{\texttt{xsf\_tda\_soc} data repository}. The \href{https://github.com/andyW296/xsf_tda_soc/blob/554bcd08bd9893f8633fcceaf41b2e837745a49e/recalculation/table-index.md}{table index} lists the source files and state indices for Tables~1--7.}
\suppdata{Supplementary material contains the notation and matrix dimensions, spin-adapted excited configurations, and spin--orbit matrix elements.}
\clearpage
\bibliographystyle{iopart-num-xtddft}
\bibliography{main}

\clearpage

\BeginSupplementary
\BNUSupplementaryTitleBlock

\section{Notation and matrix dimensions}
We use $S_i$ and $S_f$ for the total-spin quantum numbers of the reference and target states, respectively, and $M_S$ for the spin projection.
The spatial orbitals of the high-spin reference comprise $\Nc$ doubly occupied, $\No$ singly occupied, and $\Nv$ virtual orbitals. For this reference, $\No=2S_i$, and the total number of spatial orbitals is $K=\Nc+\No+\Nv$. 
Here, $\ii$ is the imaginary unit.

The notation used throughout the main text and the Supporting Information is
summarised in \cref{tab:symbols}. The dimensions of the matrices appearing in
these equations are collected in \cref{tab:matrix-dimensions}.

\begin{landscape}
\setlength{\textwidth}{\linewidth}
\setlength{\columnwidth}{\linewidth}
\begin{table}[p]
  \centering
  \setlength{\tabcolsep}{3pt}
  \caption{Symbols and corresponding explanations.}
  \begin{adjustbox}{max width=\linewidth,max totalheight=0.88\textheight,keepaspectratio}
  \begin{tabular}{ccc}
    \hhline
    Symbol & Explanation & Eq. \\
    \hline
    $\delta_{ab}$ & Kronecker delta & \\
    $\varepsilon_{abc}$ & Levi\jux Civita symbol & \\
    $\bm{\sigma}_i$, $i=x,y,z$ & Pauli matrices & \\
    $N$ & number of electrons & \\
    $\hat{T}_{pq}^\dagger(1,m)$, $m=0,\pm 1$ & components of spin tensor operator & \cref{eq:spin-tensor-components} \\
    \hline
    $p,q,r,s$ ($\bar{p}, \bar{q}, \bar{r}, \bar{s}$) & unspecified spin $\alpha$($\beta$) orbital index & \\
    $i,j,k,l$ & doubly occupied orbital index & \\
    $a,b,c,d$ & virtual orbital index & \\
	$u,v,x,y$ & open-shell orbital index & \\
	$\sigma, \tau, \alpha, \beta$ & electron spin indices & \\
	$\hat{p}^{(\dagger)}_\alpha,\hat{q}^{(\dagger)}_\alpha$ ($\hat{p}^{(\dagger)}_\beta,\hat{q}^{(\dagger)}_\beta$) & $\alpha$($\beta$) spin orbital annihilation (creation) operator & \\
	$h_{pq},(pq|rs)$ & one- and two-electron integrals in Mulliken notation & \\
	\hline
    $\mathbf{A},\mathbf{X}_\lambda,\omega_\lambda$ & quantities in TDA equation, $\mathbf{A}\mathbf{X}_\lambda=\omega_\lambda\mathbf{X}_\lambda$ & \cref{eq:tda} \\
	$\ket{\Phi_I},\ket{\Phi_i^a},\cdots$ & excited configuration (state function) of $\ket{\Phi_0}$ & \\
    $\ket{\Psi_\lambda}=\sum_K\ket{\Phi_K}X_{K\lambda}$ & $\lambda$-th excited state of X(SF)-TDA & \\
	$S_i,S_f$ & initial and final total spin quantum numbers & \cref{eq:XSFTDA} \\
	\hline
	$h^{m}_{pq}$ & spherical components of the one-electron spin\jux orbit integral & \cref{eq:hpq1}, \cref{eq:hpq0}, \cref{eq:hpq-1} \\
	$\mathbf{H}^{\mathrm{eff}}=[H^{\mathrm{eff}}_{IJ}]$ & effective Hamiltonian, $\mathbf{H}^{\mathrm{eff}}=\bm{\Omega}+\mathbf{H}^{\mathrm{SO}}$ & \cref{eq:socsi-effective-hamiltonian} \\
	$\bm{\Omega}=[\Omega_{IJ}]$ & diagonal matrix of spin-free excitation energies, $\Omega_{IJ}=\omega_I\delta_{IJ}$ & \\
	$\hat{h}^{\mathrm{SO}}$ & effective one-body spin\jux orbit operator & \cref{eq:soc-spin-tensor-expansion} \\
	$\hat{h}^m$ & $\hat{h}^{m}=\sum_{pq}h_{pq}^{m}\hat{T}_{pq}^{\dagger}(1,S-S')$ & \\
	$\mathbf{H}^{\mathrm{SO}}=[H_{IJ}^{\mathrm{SO}}]$ & spin\jux orbit coupling matrix, $H_{IJ}^{\mathrm{SO}}=\mel{\Psi_I}{\hat{h}^{\mathrm{SO}}}{\Psi_J}$ & \cref{eq:socsi-matrix-elements} \\
	$w(S,M_S,S',M_S')$ & geometry factor & \cref{eq:gfw} \\
	$\ket{\Phi_K^{S M_S}}$ & configuration $K$ with total spin $S$ and spin projection $M_S$ & \\
	\hline
	$\hat{H},\hat{H}^{\mathrm{sf}},\hat{H}^{\mathrm{sd}}$ & relativistic Hamiltonian, spin-free part, spin-dependent part & \cref{eq:relativistic-hamiltonian-partition} \\
	$\mathbf{h}_{+,\mathrm{sf}},\mathbf{h}^{\mathrm{X2C}}_{+,\mathrm{sf}}$ & spin-free one-electron matrix and its X2C form & \cref{eq:x2c-hamiltonian} \\
	$\mathbf{E}_{+,1},\mathbf{F}_{\mathrm{SO,2e}},\mathbf{L}_{\mathrm{SO,2e}}$ & one- and mean-field two-electron spin\jux orbit matrices & \cref{eq:so-dkh1-one-electron}, \cref{eq:so-dkh1-two-electron}, \cref{eq:so-dkh1-intermediate} \\
	$\mathbf{G}_{\mathrm{SO}}^{XY},\mathbf{g}^{XY,i}=[g_{\mu\nu}^{XY,i}]$ & $\mathbf{G}_{\mathrm{SO}}^{XY}=\ii\sum_{i=x,y,z}\bm{\sigma}_i\mathbf{g}^{XY,i}$, $X,Y\in\{\mathrm{L},\mathrm{S}\}$ & \cref{eq:G-SO-pauli} \\
	$\mathbf{X}_0,\mathbf{R}_{+,0}$ & X2C decoupling and renormalisation matrices & \cref{eq:x2c-hamiltonian}, \cref{eq:x2c-renormalization} \\
    \hhline
  \end{tabular}
  \end{adjustbox}
  \label{tab:symbols}
\end{table}
\end{landscape}
\clearpage

\begin{landscape}
\setlength{\textwidth}{\linewidth}
\setlength{\columnwidth}{\linewidth}
\begin{table}[p]
  \centering
  \setlength{\tabcolsep}{12pt}
  \caption{Dimensions of the matrices used in the main text. Here, $N$,
  $\Nc$, $\No$, $\Nv$, $K$, $\Nb$, and $\Ns$ denote the numbers
  of electrons, doubly occupied spatial orbitals, open-shell spatial orbitals,
  virtual spatial orbitals, spatial orbitals, basis functions in the decontracted X2C
  working basis, and states in the state-interaction
  model space including all spin-projection components, respectively. Where two dimensions are separated by ``or'',
  they refer to the decontracted X2C basis and MO basis, respectively. The dimension $N(2K-N)$ refers to the aggregate unadapted space containing all spin channels, not to an individual spin-adapted response block. The complete projection $\mathbf V$ has dimension $D_-\times(D_--1)$, where $D_-=(\Nc+\No)(\No+\Nv)$. Spatial matrices in spin-dependent products carry implicit identity factors in spin space.}
  \begin{adjustbox}{max width=\linewidth,max totalheight=0.84\textheight,keepaspectratio}
  \begin{tabular}{ccc}
    \hhline
    Symbol & Dimension & Ref. \\
    \hline
    $\mathbf{A}$ & $N(2K-N)\times N(2K-N)$ & \cref{eq:tda} \\
    $\mathbf{f}^{\sigma}$ & $K\times K$ & \cref{eq:ks-fock} \\
    $\mathbf{K}$ & $N(2K-N)\times N(2K-N)$ & \cref{eq:tda-xc} \\
    $\mathbf{K}_{\mathrm{xc}}$ & $N(2K-N)\times N(2K-N)$ & \cref{eq:spin-conserving-xc} \\
    $\mathbf{V}^{\mathrm{O_1O_1}}$ & $\No\times(\No-1)$ & \cref{eq:Vo1o1} \\
    \hline
    $\mathbf{h}^{\mathrm{SO}}$ & $2K\times2K$ & \cref{eq:soc-one-electron-integral} \\
    $\mathbf{V}^{j}=[V_{pq}^{j}]$ & $K\times K$ per Cartesian component & \cref{eq:soc-one-electron-integral} \\
    $\mathbf{H}^{\mathrm{eff}},\bm{\Omega}$ & $\Ns\times\Ns$ & \cref{eq:socsi-effective-hamiltonian} \\
    $\mathbf{H}^{\mathrm{SO}}$ & $\Ns\times\Ns$ & \cref{eq:socsi-matrix-elements} \\
    \hline
    $\mathbf{h}_{+,\mathrm{sf}}$ & $\Nb\times\Nb$ or $K\times K$ (contracted) & \cref{eq:spin-free-hamiltonian}, \cref{eq:x2c-hamiltonian} \\
    $\mathbf{h}_{+,\mathrm{sf}}^{\mathrm{X2C}}$ & $\Nb\times\Nb$ or $K\times K$ (contracted) & \cref{eq:x2c-hamiltonian} \\
    $\mathbf{S}$ & $\Nb\times\Nb$ & \cref{eq:x2c-renormalization} \\
    $\mathbf{T},\mathbf{V}_{\mathrm{nuc}}$& $\Nb\times\Nb$ & \cref{eq:x2c-hamiltonian} \\
    $\mathbf{W}^{\mathrm{sf}}$ & $\Nb\times\Nb$ & \cref{eq:W-sf} \\
    $\tilde{\mathbf{S}}_{+,0}$ & $\Nb\times\Nb$ & \cref{eq:x2c-modified-overlap} \\
    $\mathbf{X}_0$ & $\Nb\times\Nb$ & \cref{eq:x2c-hamiltonian} \\
    $\mathbf{R}_{+,0}$ & $\Nb\times\Nb$ & \cref{eq:x2c-renormalization} \\
    \hline
    $\mathbf{W}^{\mathrm{sd}}$ & $2\Nb\times2\Nb$ & \cref{eq:W-sd} \\
    $\mathbf{E}_{+,1}$ & $2\Nb\times2\Nb$ or $2K\times2K$ (contracted) & \cref{eq:so-dkh1-one-electron} \\
    $\mathbf{F}_{\mathrm{SO,2e}}$ & $2\Nb\times2\Nb$ or $2K\times2K$ (contracted) & \cref{eq:so-dkh1-two-electron} \\
    $\mathbf{L}_{\mathrm{SO,2e}}$ & $2\Nb\times2\Nb$ & \cref{eq:so-dkh1-intermediate} \\
    $\mathbf{G}_{\mathrm{SO}}^{XY}$ & $2\Nb\times2\Nb$ & \cref{eq:G-SO-pauli} \\
    $\mathbf{g}^{XY,i}$ & $\Nb\times\Nb$ & \cref{eq:spatial-so-matrices} \\
    $\mathbf{P}^{\mathrm{LL}},\mathbf{P}^{\mathrm{LS}},\mathbf{P}^{\mathrm{SL}},\mathbf{P}^{\mathrm{SS}}$ & $\Nb\times\Nb$ & \cref{eq:x2c-density-blocks} \\
    $\mathbf{P},\mathbf{P}^{\alpha},\mathbf{P}^{\beta}$ & $\Nb\times\Nb$ & \cref{eq:spin-averaged-density} \\
    \hhline
  \end{tabular}
  \end{adjustbox}
  \label{tab:matrix-dimensions}
\end{table}
\end{landscape}
\clearpage

For $S_i\geq1$, the spin-adapted channel dimensions are
\begin{align*}
 d_{S_i-1}&=\Nc\Nv+\Nc\No+\No\Nv+\No^2-1,\\
 d_{S_i}&=2\Nc\Nv+\Nc\No+\No\Nv,\\
 d_{S_i+1}&=\Nc\Nv.
\end{align*}
The reference configuration is additional to these excited-configuration spaces. For $n_-,n_0,n_+$ selected roots in the respective channels and $n_{\mathrm{ref}}$ reference multiplets, the SOC-SI dimension is
\begin{equation*}
 \Ns=(2S_i-1)n_-+(2S_i+1)(n_0+n_{\mathrm{ref}})+(2S_i+3)n_+.
\end{equation*}
With 20 roots per channel and one reference multiplet, this gives 244 states for a quartet reference and 183 for a triplet reference.

\section{Basis for high-spin open-shell states}\label{sec:configurations-excited}
The ten spin-adapted excited configurations that, together with the reference
state $\ket{\Phi_0^{SS}}$, define the set of 11 configuration classes used to evaluate
the spin\jux orbit matrix elements are summarised in
\cref{tab:excited-configurations}. For each final total spin $S'$, the table gives
the spin-tensor form and the corresponding expansion.

\begin{landscape}
\setlength{\textwidth}{\linewidth}
\setlength{\columnwidth}{\linewidth}
\begin{table}[p]
  \centering
  \caption{
  Spin-adapted excited configurations with final total spin $S'=S-1,S,S+1$
  generated from the reference state $\ket{\Phi_0^{SS}}$. The configuration
  class $\mathrm{O_1O_1}(1)$ is listed in its original, nonorthogonal form.
  }
  
 \setlength{\tabcolsep}{10pt}
 \begin{adjustbox}{max width=\linewidth,max totalheight=0.88\textheight,keepaspectratio}
  \begin{tabular}{cccc}
    \hhline
    $S'$& Type & Excited states & Expanded form \\
    \hline
    \multirow{6}{*}{$S-1$} & \multirow{2}{*}{CV(1)} & \multirow{2}{*}{$[\hat{T}_{\mathrm{CV}}^\dagger(1)\times\kett{S}]_{S-1}^{S-1}$} & $\ket{\Phi_{ai}^{(S-1)(S-1)}} = \sqrt\frac{2S-1}{2S+1} \ket{\Phi_{i}^{\bar{a}}} - \frac{1}{2S}\sqrt{\frac{2S-1}{2S+1}}\sum_{x}(\ket{\Phi_{ix}^{a\bar{x}}} - \ket{\Phi_{\bar{i}x}^{\bar{a}\bar{x}}}) $ \\
    	 & & & $- \frac{1}{2S\sqrt{(2S+1)(2S-1)}} \sum_{xy}\ket{\Phi_{\bar{i}xy}^{a\bar{x}\bar{y}}}$\\
         & CO(1) & $\sqrt{\frac{2S}{2S+1}}[\hat{T}_{\mathrm{CO}}^\dagger(1)\times\kett{S}]_{S-1}^{S-1}$ & $\ket{\Phi_{ui}^{(S-1)(S-1)}} = \sqrt{\frac{2S-1}{2S}} \ket{\Phi_i^{\bar{u}}} + \frac{1}{\sqrt{2S(2S-1)}} \sum_{x\neq u} \ket{\Phi_{\bar{i}x}^{\bar{u}\bar{x}}}$ \\
         & OV(1) & $\sqrt{\frac{2S}{2S+1}}[\hat{T}_{\mathrm{OV}}^\dagger(1)\times\kett{S}]_{S-1}^{S-1}$ & $\ket{\Phi_{au}^{(S-1)(S-1)}} = \sqrt{\frac{2S-1}{2S}} \ket{\Phi_u^{\bar{a}}} - \frac{1}{\sqrt{2S(2S-1)}} \sum_{x\neq u} \ket{\Phi_{ux}^{a\bar{x}}}$ \\
         & $\mathrm{O_1O_2}(1)$ & $\sqrt{\frac{2S-1}{2S+1}}[\hat{T}_{\mathrm{O_1O_2}}^\dagger(1)\times\kett{S}]_{S-1}^{S-1}$ & $\ket{\Phi_{uv}^{(S-1)(S-1)}} = \ket{\Phi_v^{\bar{u}}}$ \\
         & $\mathrm{O_1O_1}(1)$ & $\sqrt{\frac{2S-1}{2S+1}}[\hat{T}_{\mathrm{O_1O_1}}^\dagger(1)\times\kett{S}]_{S-1}^{S-1}$ & $\ket{\Phi_{u}^{(S-1)(S-1)}} = \ket{\Phi_u^{\bar{u}}}-\frac{1}{2S}\sum_{x}\ket{\Phi_x^{\bar{x}}}$ \\
    \hline
     \multirow{4}{*}{$S$} & CV(0) & $[\hat{S}_{\mathrm{CV}}^\dagger(0)\times\kett{S}]_{S}^{S}$ & $\ket{\Phi_{ai,1}^{SS}} = \frac{1}{\sqrt{2}}(\ket{\Phi_i^a}+\ket{\Phi_{\bar{i}}^{\bar{a}}})$ \\
         & CO(0) & $\sqrt2[\hat{S}_{\mathrm{CO}}^\dagger(0)\times\kett{S}]_{S}^{S}$ & $\ket{\Phi_{ui}^{SS}} = \ket{\Phi_{\bar{i}}^{\bar{u}}}$ \\
         & OV(0) & $\sqrt2[\hat{S}_{\mathrm{OV}}^\dagger(0)\times\kett{S}]_{S}^{S}$ & $\ket{\Phi_{au}^{SS}} = \ket{\Phi_{u}^{a}}$ \\
         & CV(1) & $[\hat{T}_{\mathrm{CV}}^\dagger(1)\times\kett{S}]_{S}^{S}$ & $\ket{\Phi_{ai,2}^{SS}} = -\sqrt{\frac{S}{2(S+1)}}\big(\ket{\Phi_i^a} - \ket{\Phi_{\bar{i}}^{\bar{a}}}+\frac{1}{S}\sum_x\ket{\Phi_{\bar{i}x}^{a\bar{x}}}\big)$ \\
    \hline
    $S+1$& CV(1) & $[\hat{T}_{\mathrm{CV}}^\dagger(1)\times\kett{S}]_{S+1}^{S+1}$ & $\ket{\Phi_{ai}^{(S+1)(S+1)}} = -\ket{\Phi_{\bar{i}}^a}$ \\
    \hhline
 \end{tabular}
  \end{adjustbox}
 \label{tab:excited-configurations}
\end{table}
\end{landscape}

For X-TDA states, the configuration coefficients $X_{KI}$ are obtained directly from the response vectors. XSF-TDA requires an additional basis transformation because its spin-flip-down equation is solved in the projected orthonormal basis defined in the main text. Only the $\mathrm{O_1O_1}(1)$ block is affected. Denoting the original configurations by $\ket{\Phi_v}$ and the projected ones by $\ket{\Phi'_u}$, their relation is
\begin{equation}
	\ket{\Phi'_u}=\sum_v\ket{\Phi_v}V_{vu}^{\mathrm{O_1O_1}}.
\end{equation}
Writing $X_{uI}$ for the response coefficient of the projected configuration $\ket{\Phi'_u}$, we obtain
\begin{equation}
	\ket{\Psi_I^{\mathrm{O_1O_1}}}
	=\sum_u X_{uI}\ket{\Phi'_u}
	=\sum_v X^{\mathrm{orig}}_{vI}\ket{\Phi_v},
	\qquad
	X^{\mathrm{orig}}_{vI}=\sum_u V_{vu}^{\mathrm{O_1O_1}}X_{uI}.
	\label{eq:xsf-tda-back-transformation}
\end{equation}
For the full response vector, $\mathbf X^{\mathrm{orig}}=\mathbf V\mathbf X$, with all other excitation blocks left unchanged. These coefficients in the original spin-adapted configuration basis are the $X_{KI}$ used to evaluate the SOC matrix elements.

\clearpage
\section{Spin\jux orbit matrix elements}\label{sec:hm-mel-61}
The 61 independent upper-triangular matrix-element classes among the 11 configuration classes
defined in \cref{sec:configurations-excited} are collected below.
For readability, entries 1\jux27 and 28\jux61 are listed separately in
\cref{tab:hm-mel-1-27,tab:hm-mel-28-61}; Ref. denotes the reference state
$\ket{\Phi_0^{SS}}$. For each bra and ket, the Spin column gives the total spin of the configuration and the Type column uses the excitation classes of \cref{tab:excited-configurations}. For example, $S-1$ with $\mathrm{CV}(1)$ denotes a core--virtual excitation generated by a rank-one spin tensor and coupled to total spin $S-1$, where $S$ is the reference spin. The number in parentheses is the tensor rank.

The spin-tensor components are defined in
\cref{eq:spin-tensor-components} of the main text. For completeness, these
definitions are reproduced here:
\begin{align*}
	\hat{T}_{pq}^\dagger(1,1) &= -\hat{p}_\alpha^\dagger \hat{q}_\beta,\\
	\hat{T}_{pq}^\dagger(1,0) &= \frac{1}{\sqrt{2}}\big(\hat{p}_\alpha^\dagger \hat{q}_\alpha - \hat{p}_\beta^\dagger\hat{q}_\beta\big),\\
	\hat{T}_{pq}^\dagger(1,-1) &= \hat{p}_\beta^\dagger \hat{q}_\alpha.
\end{align*}
The matrix elements listed in \cref{tab:hm-mel-1-27,tab:hm-mel-28-61} are then
evaluated using \cref{eq:hm-mel} of the main text:
\begin{equation*}
	\mel{\Phi_K^{SS}}{\hat{h}^{m}}{\Phi_L^{S'S'}}
	=
	\sum_{pq}h_{pq}^{m}
	\mel{\Phi_K^{SS}}{\hat{T}_{pq}^\dagger(1,S-S')}{\Phi_L^{S'S'}}.
\end{equation*}
To derive \cref{eq:fixed-m-exchange} of the main text, set $\mu=S-S'$ and denote the configuration matrix element above by $A^m_{KL}$. For real spatial orbitals, each Cartesian integral satisfies $V^j_{qp}=-V^j_{pq}$. Since $h^m$ is a linear combination of these integrals, $h^m_{qp}=-h^m_{pq}$ for each fixed $m$, even when $h^m_{pq}$ is complex.

The spin-tensor definitions above give
$[\hat T^\dagger_{pq}(1,\mu)]^\dagger=(-1)^\mu\hat T^\dagger_{qp}(1,-\mu)$.
For the configurations in \cref{tab:excited-configurations}, the spin-tensor matrix elements are real. Interchanging bra and ket in this factor and then relabelling the orbital indices gives
\begin{align*}
  A^m_{KL}
  &=(-1)^\mu\sum_{pq} h^m_{pq}
      \mel{\Phi_L^{S'S'}}{\hat T^\dagger_{qp}(1,-\mu)}{\Phi_K^{SS}}\\
  &=(-1)^\mu\sum_{pq} h^m_{qp}
      \mel{\Phi_L^{S'S'}}{\hat T^\dagger_{pq}(1,-\mu)}{\Phi_K^{SS}}\\
  &=-(-1)^{S-S'} A^m_{LK}.
\end{align*}
For $S=S'$, this gives $A^m_{LK}=-A^m_{KL}$ for each of the three spherical components.

\begin{landscape}
\setlength{\textwidth}{\linewidth}
\setlength{\columnwidth}{\linewidth}
\begin{table}[p]
  \centering
  \setlength{\tabcolsep}{6pt}
  \caption{Matrix elements $\mel{\Phi_K^{SS}}{\hat{h}^m}{\Phi_L^{S'S'}}$ among the 11 configuration classes: entries 1\jux27.}
  \label{tab:hm-mel-1-27}
  \begin{adjustbox}{max width=\linewidth,max totalheight=0.88\textheight,keepaspectratio}
  \begin{tabular}{cccccl}
    \hhline
    No. & \multicolumn{2}{c}{Bra} & \multicolumn{2}{c}{Ket} & Matrix element \\
    \cmidrule(lr){2-3}\cmidrule(lr){4-5}
    & Spin & Type & Spin & Type & \\
    \hline
    1.~ & $S-1$ & $\mathrm{CV}(1)$ & $S-1$ & $\mathrm{CV}(1)$ & $\mel{\Phi_{ai}^{(S-1)(S-1)}}{\hat{h}^m}{\Phi_{bj}^{(S-1)(S-1)}}=\frac{1-S}{S\sqrt{2}}(h_{ab}^m\delta_{ij}+h_{ji}^m\delta_{ab})$ \\
    2.~ & $S-1$ & $\mathrm{CV}(1)$ & $S-1$ & $\mathrm{CO}(1)$ & $\mel{\Phi_{ai}^{(S-1)(S-1)}}{\hat{h}^m}{\Phi_{tj}^{(S-1)(S-1)}}=\frac{1-S}{2S}\sqrt{\frac{2S+1}{S}}h_{at}^m\delta_{ij}$ \\
    3.~ & $S-1$ & $\mathrm{CV}(1)$ & $S-1$ & $\mathrm{OV}(1)$ & $\mel{\Phi_{ai}^{(S-1)(S-1)}}{\hat{h}^m}{\Phi_{bt}^{(S-1)(S-1)}}=\frac{1-S}{2S}\sqrt{\frac{2S+1}{S}}h_{ti}^m\delta_{ab}$ \\
    4.~ & $S-1$ & $\mathrm{CV}(1)$ & $S-1$ & $\mathrm{O_1O_2}(1)$ & $\mel{\Phi_{ai}^{(S-1)(S-1)}}{\hat{h}^m}{\Phi_{tw}^{(S-1)(S-1)}}=0$ \\
    5.~ & $S-1$ & $\mathrm{CV}(1)$ & $S-1$ & $\mathrm{O_1O_1}(1)$ & $\mel{\Phi_{ai}^{(S-1)(S-1)}}{\hat{h}^m}{\Phi_{t}^{(S-1)(S-1)}}=0$ \\
    6.~ & $S-1$ & $\mathrm{CV}(1)$ & $S$ & Ref. & $\mel{\Phi_{ai}^{(S-1)(S-1)}}{\hat{h}^m}{\Phi_{0}^{SS}}=\sqrt{\frac{2S-1}{2S+1}}h_{ai}^m$ \\
    7.~ & $S-1$ & $\mathrm{CV}(1)$ & $S$ & $\mathrm{CV}(0)$ & $\mel{\Phi_{ai}^{(S-1)(S-1)}}{\hat{h}^m}{\Phi_{bj,1}^{SS}}=\frac{1}{\sqrt{2}}\sqrt{\frac{2S-1}{2S+1}}(h_{ab}^m\delta_{ij} - h_{ji}^m\delta_{ab})$ \\
    8.~ & $S-1$ & $\mathrm{CV}(1)$ & $S$ & $\mathrm{CO}(0)$ & $\mel{\Phi_{ai}^{(S-1)(S-1)}}{\hat{h}^m}{\Phi_{tj}^{SS}}=-\frac{1}{2S}\sqrt{\frac{2S-1}{2S+1}}h^m_{at}\delta_{ij}$ \\
    9.~ & $S-1$ & $\mathrm{CV}(1)$ & $S$ & $\mathrm{OV}(0)$ & $\mel{\Phi_{ai}^{(S-1)(S-1)}}{\hat{h}^m}{\Phi_{bt}^{SS}}=\frac{1}{2S}\sqrt{\frac{2S-1}{2S+1}}h_{ti}^m\delta_{ab}$ \\
    10.~ & $S-1$ & $\mathrm{CV}(1)$ & $S$ & $\mathrm{CV}(1)$ & $\mel{\Phi_{ai}^{(S-1)(S-1)}}{\hat{h}^m}{\Phi_{bj,2}^{SS}}=-\sqrt{\frac{(1+S)(2S-1)}{2S(2S+1)}} (h_{ab}^{m}\delta_{ij} + h_{ji}^m\delta_{ab})$ \\
    \hline
    11.~ & $S-1$ & $\mathrm{CO}(1)$ & $S-1$ & $\mathrm{CO}(1)$ & $\mel{\Phi_{ui}^{(S-1)(S-1)}}{\hat{h}^m}{\Phi_{tj}^{(S-1)(S-1)}}=-\frac{S-1}{S\sqrt{2}}\big(h_{ji}^m\delta_{ut}+\frac{2S+1}{2S-1}h_{ut}^m\delta_{ij}\big)$ \\
    12.~ & $S-1$ & $\mathrm{CO}(1)$ & $S-1$ & $\mathrm{OV}(1)$ & $\mel{\Phi_{ui}^{(S-1)(S-1)}}{\hat{h}^m}{\Phi_{bt}^{(S-1)(S-1)}}=0$ \\
    13.~ & $S-1$ & $\mathrm{CO}(1)$ & $S-1$ & $\mathrm{O_1O_2}(1)$ & $\mel{\Phi_{ui}^{(S-1)(S-1)}}{\hat{h}^m}{\Phi_{tw}^{(S-1)(S-1)}}=-\frac{S-1}{\sqrt{S(2S-1)}}h_{wi}^m\delta_{ut}$ \\
    14.~ & $S-1$ & $\mathrm{CO}(1)$ & $S-1$ & $\mathrm{O_1O_1}(1)$ & $\mel{\Phi_{ui}^{(S-1)(S-1)}}{\hat{h}^m}{\Phi_{t}^{(S-1)(S-1)}}=-\frac{1}{2\sqrt{S(2S-1)}}h_{ui}^m\Big(\frac{1-S}{S}+2(S-1)\delta_{ut}\Big)$ \\
    15.~ & $S-1$ & $\mathrm{CO}(1)$ & $S$ & Ref. & $\mel{\Phi_{ui}^{(S-1)(S-1)}}{\hat{h}^m}{\Phi_{0}^{SS}}=\sqrt{\frac{2S-1}{2S}}h_{ui}^m$ \\
    16.~ & $S-1$ & $\mathrm{CO}(1)$ & $S$ & $\mathrm{CV}(0)$ & $\mel{\Phi_{ui}^{(S-1)(S-1)}}{\hat{h}^m}{\Phi_{bj,1}^{SS}}=\frac{1}{2}\sqrt{\frac{2S-1}{S}}h_{ub}^m\delta_{ij}$ \\
    17.~ & $S-1$ & $\mathrm{CO}(1)$ & $S$ & $\mathrm{CO}(0)$ & $\mel{\Phi_{ui}^{(S-1)(S-1)}}{\hat{h}^m}{\Phi_{tj}^{SS}}=-\sqrt{\frac{2S-1}{2S}} \Big(h_{ji}^m\delta_{ut} + \frac{1}{2S-1}h_{ut}^m\delta_{ij}\Big)$ \\
    18.~ & $S-1$ & $\mathrm{CO}(1)$ & $S$ & $\mathrm{OV}(0)$ & $\mel{\Phi_{ui}^{(S-1)(S-1)}}{\hat{h}^m}{\Phi_{bt}^{SS}}=0$ \\
    19.~ & $S-1$ & $\mathrm{CO}(1)$ & $S$ & $\mathrm{CV}(1)$ & $\mel{\Phi_{ui}^{(S-1)(S-1)}}{\hat{h}^m}{\Phi_{bj,2}^{SS}}=-\frac{\sqrt{(S+1)(2S-1)}}{2S}h_{ub}^m\delta_{ij}$ \\
    \hline
    20.~ & $S-1$ & $\mathrm{OV}(1)$ & $S-1$ & $\mathrm{OV}(1)$ & $\mel{\Phi_{au}^{(S-1)(S-1)}}{\hat{h}^m}{\Phi_{bt}^{(S-1)(S-1)}}=-\frac{S-1}{S\sqrt{2}}\big(h_{ab}^m\delta_{ut}+\frac{2S+1}{2S-1}h_{tu}^m\delta_{ab}\big)$ \\
    21.~ & $S-1$ & $\mathrm{OV}(1)$ & $S-1$ & $\mathrm{O_1O_2}(1)$ & $\mel{\Phi_{au}^{(S-1)(S-1)}}{\hat{h}^m}{\Phi_{tw}^{(S-1)(S-1)}}=\frac{1-S}{\sqrt{S(2S-1)}}h_{at}^m\delta_{uw}$ \\
    22.~ & $S-1$ & $\mathrm{OV}(1)$ & $S-1$ & $\mathrm{O_1O_1}(1)$ & $\mel{\Phi_{au}^{(S-1)(S-1)}}{\hat{h}^m}{\Phi_{t}^{(S-1)(S-1)}}=-\frac{1}{2\sqrt{S(2S-1)}}h_{au}^m\Big(\frac{1-S}{S}+2(S-1)\delta_{ut}\Big)$ \\
    23.~ & $S-1$ & $\mathrm{OV}(1)$ & $S$ & Ref. & $\mel{\Phi_{au}^{(S-1)(S-1)}}{\hat{h}^m}{\Phi_{0}^{SS}}=\sqrt{\frac{2S-1}{2S}}h_{au}^m$ \\
    24.~ & $S-1$ & $\mathrm{OV}(1)$ & $S$ & $\mathrm{CV}(0)$ & $\mel{\Phi_{au}^{(S-1)(S-1)}}{\hat{h}^m}{\Phi_{bj,1}^{SS}}=-\frac{1}{2}\sqrt{\frac{2S-1}{S}}h_{ju}^m\delta_{ab}$ \\
    25.~ & $S-1$ & $\mathrm{OV}(1)$ & $S$ & $\mathrm{CO}(0)$ & $\mel{\Phi_{au}^{(S-1)(S-1)}}{\hat{h}^m}{\Phi_{tj}^{SS}}=0$ \\
    26.~ & $S-1$ & $\mathrm{OV}(1)$ & $S$ & $\mathrm{OV}(0)$ & $\mel{\Phi_{au}^{(S-1)(S-1)}}{\hat{h}^m}{\Phi_{bt}^{SS}}=\sqrt{\frac{2S-1}{2S}} \Big( h_{ab}^m\delta_{ut} + \frac{1}{2S-1}h_{tu}^m\delta_{ab}\Big)$ \\
    27.~ & $S-1$ & $\mathrm{OV}(1)$ & $S$ & $\mathrm{CV}(1)$ & $\mel{\Phi_{au}^{(S-1)(S-1)}}{\hat{h}^m}{\Phi_{bj,2}^{SS}}=-\frac{\sqrt{(S+1)(2S-1)}}{2S}h_{ju}^m\delta_{ab}$ \\
    \hhline
  \end{tabular}
  \end{adjustbox}
\end{table}
\end{landscape}

\clearpage
\begin{landscape}
\setlength{\textwidth}{\linewidth}
\setlength{\columnwidth}{\linewidth}
\begin{table}[p]
  \centering
  \setlength{\tabcolsep}{6pt}
  \caption{Matrix elements $\mel{\Phi_K^{SS}}{\hat{h}^m}{\Phi_L^{S'S'}}$ among the 11 configuration classes: entries 28\jux61.}
  \label{tab:hm-mel-28-61}
  \begin{adjustbox}{max width=\linewidth,max totalheight=0.88\textheight,keepaspectratio}
  \begin{tabular}{cccccl}
    \hhline
    No. & \multicolumn{2}{c}{Bra} & \multicolumn{2}{c}{Ket} & Matrix element \\
    \cmidrule(lr){2-3}\cmidrule(lr){4-5}
    & Spin & Type & Spin & Type & \\
    \hline
    28.~ & $S-1$ & $\mathrm{O_1O_2}(1)$ & $S-1$ & $\mathrm{O_1O_2}(1)$ & $\mel{\Phi_{uv}^{(S-1)(S-1)}}{\hat{h}^m}{\Phi_{tw}^{(S-1)(S-1)}}=-\frac{1}{\sqrt{2}}(h_{wv}^m\delta_{ut} + h_{ut}^m\delta_{vw})$ \\
    29.~ & $S-1$ & $\mathrm{O_1O_2}(1)$ & $S-1$ & $\mathrm{O_1O_1}(1)$ & $\mel{\Phi_{uv}^{(S-1)(S-1)}}{\hat{h}^m}{\Phi_{t}^{(S-1)(S-1)}}=-\frac{1}{\sqrt{2}}(h_{uv}^m\delta_{ut} + h_{uv}^m(\delta_{vt}-\frac{1}{S}))$ \\
    30.~ & $S-1$ & $\mathrm{O_1O_2}(1)$ & $S$ & Ref. & $\mel{\Phi_{uv}^{(S-1)(S-1)}}{\hat{h}^m}{\Phi_{0}^{SS}}=h_{uv}^m$ \\
    31.~ & $S-1$ & $\mathrm{O_1O_2}(1)$ & $S$ & $\mathrm{CV}(0)$ & $\mel{\Phi_{uv}^{(S-1)(S-1)}}{\hat{h}^m}{\Phi_{bj,1}^{SS}}=0$ \\
    32.~ & $S-1$ & $\mathrm{O_1O_2}(1)$ & $S$ & $\mathrm{CO}(0)$ & $\mel{\Phi_{uv}^{(S-1)(S-1)}}{\hat{h}^m}{\Phi_{tj}^{SS}}=-h_{jv}^m\delta_{tu}$ \\
    33.~ & $S-1$ & $\mathrm{O_1O_2}(1)$ & $S$ & $\mathrm{OV}(0)$ & $\mel{\Phi_{uv}^{(S-1)(S-1)}}{\hat{h}^m}{\Phi_{bt}^{SS}}=h_{ub}^m\delta_{vt}$ \\
    34.~ & $S-1$ & $\mathrm{O_1O_2}(1)$ & $S$ & $\mathrm{CV}(1)$ & $\mel{\Phi_{uv}^{(S-1)(S-1)}}{\hat{h}^m}{\Phi_{bj,2}^{SS}}=0$ \\
    \hline
    35.~ & $S-1$ & $\mathrm{O_1O_1}(1)$ & $S-1$ & $\mathrm{O_1O_1}(1)$ & $\mel{\Phi_{u}^{(S-1)(S-1)}}{\hat{h}^m}{\Phi_{t}^{(S-1)(S-1)}}=0$ \\
    36.~ & $S-1$ & $\mathrm{O_1O_1}(1)$ & $S$ & Ref. & $\mel{\Phi_{u}^{(S-1)(S-1)}}{\hat{h}^m}{\Phi_{0}^{SS}}=0$ \\
    37.~ & $S-1$ & $\mathrm{O_1O_1}(1)$ & $S$ & $\mathrm{CV}(0)$ & $\mel{\Phi_{u}^{(S-1)(S-1)}}{\hat{h}^m}{\Phi_{bj,1}^{SS}}=0$ \\
    38.~ & $S-1$ & $\mathrm{O_1O_1}(1)$ & $S$ & $\mathrm{CO}(0)$ & $\mel{\Phi_{u}^{(S-1)(S-1)}}{\hat{h}^m}{\Phi_{tj}^{SS}}=- h_{jt}^m(\delta_{ut} - \frac{1}{2S})$ \\
    39.~ & $S-1$ & $\mathrm{O_1O_1}(1)$ & $S$ & $\mathrm{OV}(0)$ & $\mel{\Phi_{u}^{(S-1)(S-1)}}{\hat{h}^m}{\Phi_{bt}^{SS}}=h_{tb}^m(\delta_{ut} - \frac{1}{2S})$ \\
    40.~ & $S-1$ & $\mathrm{O_1O_1}(1)$ & $S$ & $\mathrm{CV}(1)$ & $\mel{\Phi_{u}^{(S-1)(S-1)}}{\hat{h}^m}{\Phi_{bj,2}^{SS}}=0$ \\
    \hline
    41.~ & $S$ & Ref. & $S$ & Ref. & $\mel{\Phi_0^{SS}}{\hat{h}^m}{\Phi_0^{SS}} = 0$ \\
    42.~ & $S$ & Ref. & $S$ & $\mathrm{CV}(0)$ & $\mel{\Phi_0^{SS}}{\hat{h}^m}{\Phi_{bj,1}^{SS}} = 0$ \\
    43.~ & $S$ & Ref. & $S$ & $\mathrm{CO}(0)$ & $\mel{\Phi_0^{SS}}{\hat{h}^m}{\Phi_{vj,1}^{SS}} = -\frac{1}{\sqrt{2}}h_{jv}^m$ \\
    44.~ & $S$ & Ref. & $S$ & $\mathrm{OV}(0)$ & $\mel{\Phi_0^{SS}}{\hat{h}^m}{\Phi_{bv,1}^{SS}} =  \frac{1}{\sqrt{2}}h_{vb}^m$ \\
    45.~ & $S$ & Ref. & $S$ & $\mathrm{CV}(1)$ & $\mel{\Phi_0^{SS}}{\hat{h}^m}{\Phi_{bj,2}^{SS}} = -\sqrt{\frac{S}{(1+S)}}h_{jb}^m$ \\
    46.~ & $S$ & Ref. & $S+1$ & $\mathrm{CV}(1)$ & $\mel{\Phi_0^{SS}}{\hat{h}^m}{\Phi_{bj}^{(S+1)(S+1)}} = -h_{jb}^m$ \\
    \hline
    47.~ & $S$ & $\mathrm{CV}(0)$ & $S$ & $\mathrm{CV}(0)$ & $\mel{\Phi_{ai,1}^{SS}}{\hat{h}^m}{\Phi_{bj,1}^{SS}} = 0$ \\
    48.~ & $S$ & $\mathrm{CV}(0)$ & $S$ & $\mathrm{CO}(0)$ & $\mel{\Phi_{ai,1}^{SS}}{\hat{h}^m}{\Phi_{vj,1}^{SS}} = -\frac{1}{2}h_{av}^m\delta_{ij}$ \\
    49.~ & $S$ & $\mathrm{CV}(0)$ & $S$ & $\mathrm{OV}(0)$ & $\mel{\Phi_{ai,1}^{SS}}{\hat{h}^m}{\Phi_{bv,1}^{SS}} = -\frac{1}{2}h_{vi}^m\delta_{ab}$ \\
    50.~ & $S$ & $\mathrm{CV}(0)$ & $S$ & $\mathrm{CV}(1)$ & $\mel{\Phi_{ai,1}^{SS}}{\hat{h}^m}{\Phi_{bj,2}^{SS}} = -\sqrt{\frac{S}{2(1+S)}}(h_{ab}^m\delta_{ij} - h_{ji}^m\delta_{ab})$ \\
    51.~ & $S$ & $\mathrm{CV}(0)$ & $S+1$ & $\mathrm{CV}(1)$ & $\mel{\Phi_{ai,1}^{SS}}{\hat{h}^m}{\Phi_{bj}^{(S+1)(S+1)}} = \frac1{\sqrt{2}}(h_{ji}^m\delta_{ab} - h_{ab}^m\delta_{ij})$ \\
    \hline
    52.~ & $S$ & $\mathrm{CO}(0)$ & $S$ & $\mathrm{CO}(0)$ & $\mel{\Phi_{ui}^{SS}}{\hat{h}^m}{\Phi_{vj,1}^{SS}} = -\frac{1}{\sqrt2}(h_{uv}^m\delta_{ij} - h_{ji}^m\delta_{uv})$ \\
    53.~ & $S$ & $\mathrm{CO}(0)$ & $S$ & $\mathrm{OV}(0)$ & $\mel{\Phi_{ui}^{SS}}{\hat{h}^m}{\Phi_{bv,1}^{SS}} = 0$ \\
    54.~ & $S$ & $\mathrm{CO}(0)$ & $S$ & $\mathrm{CV}(1)$ & $\mel{\Phi_{ui}^{SS}}{\hat{h}^m}{\Phi_{bj,2}^{SS}} = \frac{1-S}{2\sqrt{S(S+1)}}h_{ub}^m\delta_{ij}$ \\
    55.~ & $S$ & $\mathrm{CO}(0)$ & $S+1$ & $\mathrm{CV}(1)$ & $\mel{\Phi_{ui}^{SS}}{\hat{h}^m}{\Phi_{bj}^{(S+1)(S+1)}} = -h_{ub}^m\delta_{ij}$ \\
    \hline
    56.~ & $S$ & $\mathrm{OV}(0)$ & $S$ & $\mathrm{OV}(0)$ & $\mel{\Phi_{au}^{SS}}{\hat{h}^m}{\Phi_{bv,1}^{SS}} = \frac{1}{\sqrt{2}}(h_{ab}^m\delta_{uv} - h_{vu}^m\delta_{ab})$ \\
    57.~ & $S$ & $\mathrm{OV}(0)$ & $S$ & $\mathrm{CV}(1)$ & $\mel{\Phi_{au}^{SS}}{\hat{h}^m}{\Phi_{bj,2}^{SS}} = \frac{S-1}{2\sqrt{S(S+1)}}h_{ju}^m\delta_{ab}$ \\
    58.~ & $S$ & $\mathrm{OV}(0)$ & $S+1$ & $\mathrm{CV}(1)$ & $\mel{\Phi_{au}^{SS}}{\hat{h}^m}{\Phi_{bj}^{(S+1)(S+1)}} = h_{ju}^m\delta_{ab}$ \\
    \hline
    59.~ & $S$ & $\mathrm{CV}(1)$ & $S$ & $\mathrm{CV}(1)$ & $\mel{\Phi_{ai,2}^{SS}}{\hat{h}^m}{\Phi_{bj,2}^{SS}} = \frac{1}{\sqrt{2}(1+S)}(h_{ab}^m\delta_{ij} + h_{ji}^m\delta_{ab})$ \\
    60.~ & $S$ & $\mathrm{CV}(1)$ & $S+1$ & $\mathrm{CV}(1)$ & $\mel{\Phi_{ai,2}^{SS}}{\hat{h}^m}{\Phi_{bj}^{(S+1)(S+1)}} = -\sqrt{\frac{S}{2(S+1)}}(h_{ji}^m\delta_{ab}+h_{ab}^m\delta_{ij})$ \\
    \hline
    61.~ & $S+1$ & $\mathrm{CV}(1)$ & $S+1$ & $\mathrm{CV}(1)$ & $\mel{\Phi_{ai}^{(S+1)(S+1)}}{\hat{h}^m}{\Phi_{bj}^{(S+1)(S+1)}} = \frac1{\sqrt{2}}(h_{ab}^m\delta_{ij} + h_{ji}^m\delta_{ab})$ \\
    \hhline
  \end{tabular}
  \end{adjustbox}
\end{table}
\end{landscape}

\end{document}